\documentclass[10pt,aps,prl,showpacs,showkeys,twocolumn]{revtex4-2}
\usepackage{amsmath, amssymb}
\usepackage{amsthm}
\usepackage{bm}
\usepackage{graphicx}
\usepackage{subcaption}
\usepackage{xcolor}

\newtheorem{thrm}{Theorem}

\DeclareMathOperator{\tr}{Tr}
\DeclareMathOperator{\re}{Re}

\DeclareMathOperator{\diag}{diag}

\newcommand{\ket}[1]{\lvert #1\rangle}
\newcommand{\bra}[1]{\langle #1\rvert}

\newcommand{\id}{\operatorname{id}}

\begin{document}
	
\title{Detecting bound and unbound entanglement in GKP states}
\author{E. Shchukin}
\email{shchukin@uni-mainz.de}
\author{P. van Loock}
\email{loock@uni-mainz.de}
\affiliation{Johannes-Gutenberg University of Mainz, Institute of Physics, Staudingerweg 7, 55128 Mainz, Germany}

\begin{abstract}
Standard approaches to detecting Gaussian entanglement exploit second-moment
EPR-type correlations of phase-space variables via local, variance-based
uncertainty relations. We extend these concepts to non-Gaussian states,
specifically targeting Gottesman-Kitaev-Preskill (GKP) states. Starting from
higher-moment uncertainty relations for characteristic functions, we develop a
mathematical framework yielding a general family of state-optimizable
entanglement witnesses. By construction, these witnesses are never triggered by
Gaussian entanglement, regardless of its strength. Moreover, our optimized
witnesses can detect arbitrarily weak entanglement in physical pure GKP Bell
states and successfully identify entanglement in pure or lossy GKP Bell states
where Gaussian witnesses always fail and existing non-Gaussian witnesses
sometimes fail. We show that the optimal bound for states with a positive
partial transpose (PPT) can exceed the separability bound. We construct physical
two-mode PPT states for which two values of the characteristic function suffice
to detect bound entanglement.
\end{abstract}



\maketitle

\section{Introduction}

Quantum error correction typically encodes a logical qubit in several physical
qubits~\cite{Shor1995,NielsenChuang2010}, with a hardware overhead that depends
on the code~\cite{CainEtAl2026}. Bosonic
codes~\cite{ChuangLeungYamamoto1997,MichaelEtAl2016} exploit the large Hilbert
space of an oscillator to reduce the number of physical systems
required~\cite{LeghtasEtAl2013,MirrahimiEtAl2014}. The
Gottesman--Kitaev--Preskill (GKP) code~\cite{GottesmanKitaevPreskill2001}
encodes a qubit in a single oscillator mode. It has been demonstrated with
trapped ions~\cite{FluhmannEtAl2019}, superconducting
circuits~\cite{CampagneIbarcqEtAl2020}, and propagating
light~\cite{KonnoEtAl2024}. In optics, GKP encoding is particularly attractive
for correcting photon loss~\cite{NohAlbertJiang2019,HastrupAndersen2023}.
Homodyne measurements give access to the error syndromes, and a source of GKP
states can supply the non-Gaussian resource for universal quantum computation
with Gaussian operations~\cite{BaragiolaEtAl2019}.

In measurement-based quantum
computation~\cite{RaussendorfBriegel2001,MenicucciEtAl2006}, time-domain
encoding allows one to generate and measure large continuous-variable cluster
states as a sequence of optical pulses~\cite{AsavanantEtAl2019,LarsenEtAl2019}.
One way to build the higher-dimensional clusters proposed for fault-tolerant
computation~\cite{RaussendorfHarringtonGoyal2006,RaussendorfHarringtonGoyal2007,OstergaardEtAl2025}
is to fuse small entangled states of single-photon
qubits~\cite{BartolucciEtAl2023} or GKP
qubits~\cite{FukuiEtAl2018,BourassaEtAl2021,LarsenEtAl2021,Fukui2023,FukuiEtAl2026}.
Hybrid schemes combine both encodings~\cite{FukuiVanLoock2024}. The elementary
GKP resource can be as small as a Bell pair~\cite{WalsheEtAl2020}. A local
Fourier transform on one mode turns this pair into a ``dumbbell''
state~\cite{WalsheEtAl2025}.

How can we certify the entanglement of such a pair? The ideal GKP codewords are
infinite combs of delta functions~\cite{GottesmanKitaevPreskill2001}. Finite
squeezing and a finite envelope give normalizable approximations that can have a
nonzero overlap~\cite{MatsuuraYamasakiKoashi2020,Menicucci2014}. For a pure Bell
pair, the von Neumann entropy of either reduced state quantifies the
entanglement. All four GKP Bell states have been prepared in two motional modes
of a single trapped ion~\cite{FontboteSchmidtEtAl2026}. A protocol has also been
proposed for entangling GKP qubits in separate ions~\cite{AokiEtAl2026}. In an
optical experiment, photon loss can turn a pure pair into a mixed state. We seek
a test that applies directly to the two oscillators without assuming that either
one is confined to a qubit subspace.

\subsection{Modular correlations of a GKP Bell pair}

For two qubits, the Bell state $\ket{\Phi_+}=(\ket{00}+\ket{11})/\sqrt2$ is the
common $+1$ eigenstate of $X_1X_2$ and $Z_1Z_2$. This suggests measuring the
entanglement witness $I-X_1X_2-Z_1Z_2$~\cite{TothGuhne2005}. For the square GKP
code, the logical Pauli operators are represented by
displacements~\cite{GottesmanKitaevPreskill2001}
\begin{equation}\label{eq:GKPPauli}
    X=e^{-i\sqrt\pi p},\qquad Z=e^{i\sqrt\pi x},
\end{equation}
where $x$ and $p$ are the standard position and momentum operators with
$[x,p]=i$. On the full oscillator Hilbert space these displacements are unitary
but neither Hermitian nor self-inverse. The ideal code space is the common $+1$
eigenspace of $X^2$ and $Z^2$. Within this space the eigenvalues $+1$ and $-1$
of $Z$ distinguish the logical basis states $\ket{0}$ and $\ket{1}$.

The usual Bell circuit~\cite{NielsenChuang2010} prepares $\ket{\Phi_+}$ from
$\ket{00}$ by a Hadamard gate on the first qubit followed by a controlled-NOT
gate. A Fourier transform and a controlled-SUM gate implement these operations
on the oscillators~\cite{BraunsteinVanLoock2005}. The resulting stabilizers
$X_1X_2$, $Z_1^2$, $Z_1^\dagger Z_2$ and $X_2^2$ generate, by multiplication and
inversion, the equivalent symmetric set
\begin{equation}\label{eq:GKPBellStabilizers}
    U_\pm=e^{i\sqrt\pi(x_1\pm x_2)},\qquad
    V_\pm=e^{i\sqrt\pi(p_1\pm p_2)}.
\end{equation}
This form also explains why a balanced beam splitter acting on two ``qunaught''
states prepares the same Bell state~\cite{WalsheEtAl2020}. It maps the
single-mode stabilizers $e^{i\sqrt{2\pi}x_j}$ and $e^{i\sqrt{2\pi}p_j}$,
$j=1,2$, directly to the four displacements in
Eq.~\eqref{eq:GKPBellStabilizers}, up to inversion. The two preparations thus
give the same phase-space lattice~\cite{ConradEisertArzani2022}.

In a two-mode squeezed vacuum the variances of $x_1-x_2$ and $p_1+p_2$ tend to
zero with increasing squeezing. These Einstein--Podolsky--Rosen (EPR)
correlations~\cite{EinsteinPodolskyRosen1935} underlie familiar variance-based
entanglement criteria~\cite{DuanEtAl2000,Simon2000}. The ideal GKP Bell state
exhibits a modular form of EPR correlations
\begin{equation*}
    x_1\pm x_2\equiv 0\pmod{2\sqrt\pi},\quad
    p_1\pm p_2\equiv 0\pmod{2\sqrt\pi}.
\end{equation*}
For example, the possible outcomes for $x_2$ are spaced by $\sqrt\pi$. Measuring
$x_1=m\sqrt\pi$ restricts them to $x_2=(m+2k)\sqrt\pi$, $k\in\mathbb Z$,
doubling the spacing to $2\sqrt\pi$. The same holds for the momenta.

How can these conditions hold for \emph{both} signs when, for example,
$[x_1+x_2,p_1+p_2]=2i$? The local factors of $U_+$ and $V_+$ anticommute on each
mode. The two minus signs cancel, so the two-mode displacements commute. Their
expectation values are both one in the ideal Bell state. For any separable state
of the oscillators the sum of their moduli is at most one
\begin{equation}\label{eq:GKPBellWitness}
    |\langle U_+\rangle|+|\langle V_+\rangle|\leqslant 1.
\end{equation}
This follows from the local uncertainty relation $|\langle Z\rangle|^2+|\langle
X\rangle|^2\leqslant 1$ (Theorem~\ref{thrm:M2plateau}) by the Cauchy--Schwarz
inequality for product states and convexity for their mixtures.

The same bound holds for every state with a positive partial transpose (PPT), as
we show in Eq.~\eqref{eq:PPTspecial}. Thus a violation of
Eq.~\eqref{eq:GKPBellWitness} certifies a negative partial transpose (NPT). Can
we detect bound entanglement in a PPT state by choosing a different pair of
displacements?

\subsection{Entanglement from two Weyl averages}

We show that this is possible with a pair of noncommuting displacements. Each
displacement average is a value of the characteristic function of the state.
Building on uncertainty relations for characteristic
functions~\cite{PhysRevA.93.022109}, we determine how large the sum of the
moduli of two such values can be for several classes of states.

For an $n$-mode state $\rho$ and $\xi,\zeta\in\mathbb R^{2n}$ we define
\begin{equation}\label{eq:C}
    C_\rho(\xi, \zeta) = |\tr(\rho W_\xi)| + |\tr(\rho W_\zeta)|,
\end{equation}
where the Weyl operators
\begin{equation}
    W_\xi = e^{i \xi\cdot r}, \quad
    r = (x_1, p_1, \ldots, x_n, p_n)
\end{equation}
satisfy the commutation relation
\begin{equation}
    W_\xi W_\zeta=e^{-i\theta}W_\zeta W_\xi,\qquad
    \theta=\xi^{\mathsf T}J\zeta.
\end{equation}
Here $J$ is the direct sum of $n$ copies of
$\left(\begin{smallmatrix}0&1\\-1&0\end{smallmatrix}\right)$.
To estimate $\langle W_\xi\rangle$, one can measure the quadrature
$\xi\cdot r$ and average $e^{iq}$ over the outcomes $q$. Measuring
$\zeta\cdot r$ on a separate ensemble gives the second average.

The supremum of $C_\rho$ over all Gaussian states, $\mathcal G(\theta)$,
and its supremum over all physical states, $\mathcal M(\theta)$,
depend only on the symplectic product $\theta$. We obtain a closed
expression for the Gaussian bound and relate the physicality bound
to the norm of the Harper operator.

For a bipartition $A|B$ write $\xi=(\xi_A,\xi_B)$ and
$\zeta=(\zeta_A,\zeta_B)$. The local symplectic products
$\theta_j=\xi_j^{\mathsf T}J\zeta_j$, $j=A,B$, satisfy
$\theta=\theta_A+\theta_B$. We show that these two numbers determine
the tight bounds $\mathcal S(\theta_A,\theta_B)$ for separable states
and $\mathcal P(\theta_A,\theta_B)$ for PPT states, irrespective of
the number of modes on either side. Hence
\begin{equation}\label{eq:ent-cond}
    C_\rho(\xi, \zeta) > \mathcal{S}(\theta_A, \theta_B)
\end{equation}
certifies entanglement across $A|B$ for any choice of $\xi,\zeta$.

To certify non-Gaussianity at the same time, we choose the two
displacements so that $\theta_A, \theta_B \geqslant 0$. Under this
restriction the four bounds satisfy
\begin{equation}\label{eq:SPM}
    \mathcal{G}(\theta_A + \theta_B) \leqslant
    \mathcal{S}(\theta_A, \theta_B) \leqslant
    \mathcal{P}(\theta_A, \theta_B) \leqslant
    \mathcal{M}(\theta_A + \theta_B),
\end{equation}
where the last two inequalities hold for arbitrary signs of the
local products. To see the first inequality, we may evaluate the
separability bound using $e^{i\sqrt{\theta_j}x_j}$ and
$e^{i\sqrt{\theta_j}p_j}$ on each side. The product vacuum gives
$2e^{-(\theta_A+\theta_B)/4}$, and by squeezing both position
quadratures we can make the first modulus approach one. The larger
of these two values is precisely $\mathcal G(\theta_A+\theta_B)$
by Theorem~\ref{thrm:G}. Hence no Gaussian state, however strongly
entangled, can violate the separability bound for these choices of
displacements.

\subsection{Applications to GKP states}

For the physical GKP Bell states considered here, the restriction
$\theta_A,\theta_B\geqslant0$ entails no loss of detection power.
Both ideal codewords have even parity, and the Fock damping
$e^{-\epsilon\hat n}$ used to obtain finite-energy approximations
preserves this parity. The resulting two-mode state is invariant
under parity on either mode separately. This invariance survives
photon loss since the loss channel commutes with conjugation by
parity. On mode $B$, for example, it gives
\begin{equation*}
    \langle W_{\zeta_A}\otimes W_{\zeta_B}\rangle
    =\langle W_{\zeta_A}\otimes W_{-\zeta_B}\rangle.
\end{equation*}
Replacing $\zeta_B$ by $-\zeta_B$ therefore reverses the sign of
$\theta_B$ without changing $C_\rho$ or the separability bound,
which is even in each argument. The same argument applies to
mode $A$. Since parity on one mode reverses the sign of every
intermode quadrature covariance, all these covariances must
vanish. The covariance matrix thus coincides with
that of the product of the two reduced states, so criteria based
on this matrix~\cite{DuanEtAl2000,Simon2000} cannot reveal the entanglement.

For finite squeezing, the amount of entanglement can depend on
the choice of Bell state~\cite{VanLoock2011}. We optimize the displacements for
both families $\ket{\Psi_{\pm,\kappa}}$ in Eq.~\eqref{eq:Psi-pm},
where $\kappa$ parametrizes the Fock damping. In the absence of
loss, our numerical results indicate that we can detect arbitrarily
weak entanglement as $\ket{\Psi_{+,\kappa}}$ approaches the two-mode
vacuum for $\kappa\to1$. The state $\ket{\Psi_{-,\kappa}}$ remains
entangled in this limit, yet we find violations only up to
$\kappa_*\simeq0.51574$. For photon loss on one or both modes,
we compare the detection regions in the $(\kappa,\eta)$ plane
with those obtained by partial transposition and by a fourth-order
moment criterion~\cite{ShchukinVogel2005,*ShchukinVogel2006Erratum}.
Here $\eta$ is the channel transmissivity.

To detect PPT entanglement we need a strict gap between $\mathcal S$
and $\mathcal P$ in Eq.~\eqref{eq:SPM}. For $U_+$ and $V_+$ we
have $\theta_A=\theta_B=\pi$ and $\mathcal S=\mathcal P=1$.
If we replace $\sqrt\pi$ in both exponents by $\sqrt{2\pi/5}$,
the two displacements no longer commute and we find
\begin{equation*}
    \mathcal S(2\pi/5,2\pi/5)<\mathcal P(2\pi/5,2\pi/5).
\end{equation*}
Whenever both local products are rational multiples of $2\pi$,
we reduce the two optimizations to finite-dimensional problems.
For $\theta_A=\theta_B=2\pi/5$ we use a maximizing PPT matrix
to construct a mixture of two-mode GKP states. Replacing the ideal
combs on each side by finite trains of narrow wave packets preserves
positivity of the partial transpose. The strict gap ensures that
sufficiently good approximations still violate the separability
bound. For these physical PPT states, two values of the
characteristic function thus suffice to witness bound entanglement.

The same gap has a single-mode consequence. Mixing two independent
inputs on a balanced beam splitter and keeping just one output
gives a beam-splitter state. Such states have nonnegative Wigner
functions. We obtain the tight bounds for beam-splitter states
and for all Wigner-positive states, respectively, by evaluating
$\mathcal S$ and $\mathcal P$ on the diagonal
\begin{equation*}
    \mathcal B(\theta)=\mathcal S(\theta/2,\theta/2),\qquad
    \mathcal W(\theta)=\mathcal P(\theta/2,\theta/2).
\end{equation*}
The functions $\mathcal M$, $\mathcal S$ and $\mathcal P$ are
$2\pi$-periodic in each argument, whereas $\mathcal B$ and
$\mathcal W$ have period $4\pi$. At $\theta=4\pi/5$ we obtain
$\mathcal B(\theta)<\mathcal W(\theta)$. Consequently, two values of the
characteristic function can certify that a Wigner-positive state
lies outside the convex hull of beam-splitter states.

\section{Gaussian bound}

The simplest important class of states is Gaussian states. 
\begin{thrm}\label{thrm:G}
The supremum over all Gaussian states is given by
\begin{equation}\label{eq:G}
    \mathcal{G}(\theta) \equiv \sup_{\rho\in G} C_\rho(\xi, \zeta) = 
    \max(1, 2e^{-|\theta|/4}).
\end{equation}
It depends only on the symplectic product $\theta$. If $\xi=\zeta=0$,
every Gaussian state is optimal. For any other pair, the supremum is
attained if and only if $0<|\theta|\leqslant 4\log2$. In this range a
Gaussian state is optimal if and only if its covariance matrix $\gamma_*$
satisfies
\begin{equation}
    \xi^{\mathsf T}\gamma_*\xi = \zeta^{\mathsf T}\gamma_*\zeta = 
    \tfrac{1}{2}|\xi^{\mathsf T}J\zeta|, \quad
    \xi^{\mathsf T}\gamma_*\zeta = 0.
\end{equation}
Whenever the supremum is not attained, pure squeezed Gaussian states
approach it.
\end{thrm}
For $n=1$ let $\xi = (a, b)$ and $\zeta = (c, d)$. If $\theta = ad - bc$
satisfies the condition $0<|\theta|\leqslant4\log2$, then the optimal state is
pure and its wavefunction reads as
\begin{equation}
\psi_*(x)=
\sqrt[4]{\frac{|\theta|}{\pi(b^2+d^2)}}
\exp\left[-\frac{|\theta|+i(ab+cd)}{2(b^2+d^2)}x^2\right].
\end{equation}
Note that Eq.~\eqref{eq:G} is valid for any number $n$ of modes and the supremum
in this case is given explicitly by a very simple function. 

For the displacements $Z$ and $X^2$ defined by Eq.~\eqref{eq:GKPPauli},
we have $|\theta|=2\pi$. Equation~\eqref{eq:G} therefore recovers
Marek's lower bound on GKP squeezing for Gaussian states~\cite{Marek2024}
\begin{equation*}
    2-\re\langle Z\rangle-\re\langle X^2\rangle
    \geqslant 2-\mathcal G(2\pi)=1.
\end{equation*}
The Gaussian bound \eqref{eq:G} is only necessary for Gaussian states, it does
not force any non-Gaussian state to violate it. As a simple example consider the
superposition $p|0\rangle + (1-p)|1\rangle$, which is non-Gaussian for
$0\leqslant p < 1$. Yet this state does not exceed the Gaussian bound for
arbitrary choice of 2-vectors $\xi$ and $\zeta$ in Eq.~\eqref{eq:G} if
$0\leqslant p \leqslant 1/4$.

Here we should make it clear that to compute the bound we can take fixed $\xi$
and $\zeta$, but to violate the bound it is important to consider arbitrary
vectors. Denote 
\begin{equation}
    U_\theta = e^{i\sqrt{\theta}x}, \quad
    V_\theta = e^{i\sqrt{\theta}p}.
\end{equation}
A single-mode instance of the general optimization problem \eqref{eq:G} reads as
\begin{equation}
    \mathcal{G}(\theta) = \sup_{\rho\in G} 
    |\langle U_\theta \rangle| + |\langle V_\theta \rangle|.
\end{equation}
To compute the bound, we can make any simplification to the Weyl operators
$W_\xi$ and $W_\zeta$ (provided that the symplectic product of $\xi$ and $\zeta$
is fixed) and then optimize over all Gaussian states. By definition, all
Gaussian states satisfy the inequalities
\begin{equation}\label{eq:Gbound}
    |\langle U_\theta \rangle| + |\langle V_\theta \rangle|, \  
    C_\rho(\xi, \zeta) \leqslant \mathcal{G}(\theta).
\end{equation}
Since the expressions on left-hand side are convex with respect to $\rho$, any
mixture of Gaussian states also satisfies these inequalities. Maximizing both
quantities on the left over Gaussian states produces the bound on the right. But
if one wants to find a violation of the bound for a given non-Gaussian state,
there is a difference whether we consider the general sum $C_\rho(\xi, \zeta)$
or a special instance of it like $|\langle U_\theta \rangle| + |\langle V_\theta
\rangle|$.

\begin{figure*}
    \includegraphics[scale=1.0]{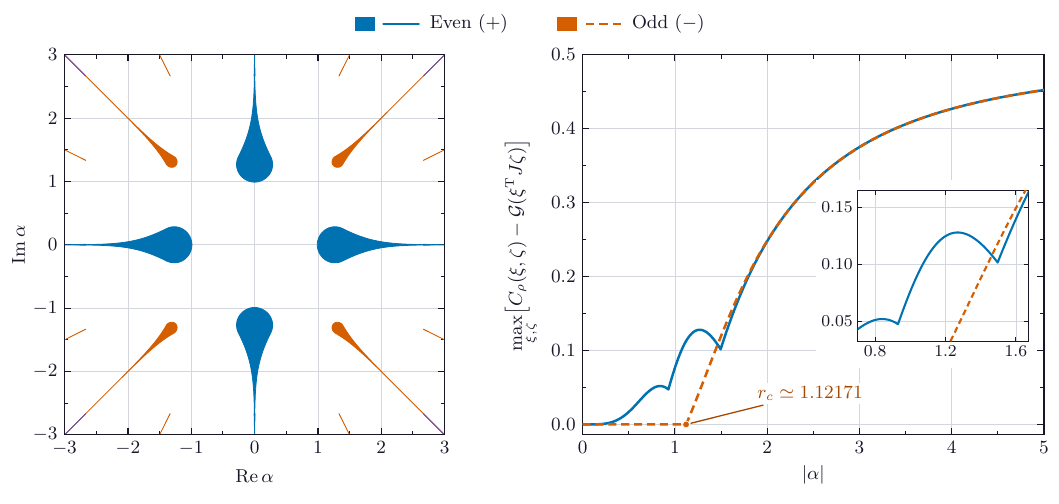}
    \caption{Regions of violations of the inequalities \eqref{eq:Gbound} for cat
    states \eqref{eq:cat}.}
    \label{fig:cat}
\end{figure*}

As an example, consider the even and odd coherent states defined via
\begin{equation}\label{eq:cat}
    |c_\pm\rangle \sim |\alpha\rangle \pm |-\alpha\rangle.
\end{equation}
These are non-Gaussian states, so they might violate the inequalities
\eqref{eq:Gbound} (these inequalities are just necessary for Gaussianity, but
not sufficient). The values of $\alpha$ where $|\langle U_\theta \rangle| +
|\langle V_\theta \rangle|$ exceeds the Gaussian bound is shown in
Fig.~\ref{fig:cat}, left. The more general quantity $C_\rho(\xi, \zeta)$
violates the bound for a much larger range of $\alpha$, Fig.~\ref{fig:cat},
right. In this case the even cat state always violates the bound (except the
case of $\alpha=0$), and the odd cat state violates the bound if $|\alpha|>r_c$,
where numerically $r_c \simeq 1.12171$. Using the general characteristic
function sum produces significantly better results than a simpler and more
restricted version.

\section{Physicality bound}

One of the main results of this work is the reduction of the unrestricted
maximum of $C_\rho(\xi, \zeta)$ over all states to a well studied quantity. In
this case the maximum also depends only on $\theta$, but it dependence on
$\theta$ is much more intricate. For $\alpha,\phi\in\mathbb R$ the Harper
operator on $\ell^2(\mathbb Z)$ is defined by
\begin{equation}\label{eq:harper}
    (H_{\alpha,\phi}x)_k
    =
    x_{k-1}+x_{k+1}
    +2\cos(2\pi\alpha k+\phi)x_k,
\end{equation}
where $k\in\mathbb Z$, Refs.~\cite{Harper1955, Hofstadter1976}. The norm of this
operator with zero phase $\phi$ we denote as
\begin{equation}\label{eq:E}
    E(\alpha) = \|H_{\alpha, 0}\|.
\end{equation}
The physicality bound $\mathcal{M}(\theta)$ can be
expressed in terms of the norm of this operator.
\begin{thrm}\label{thrm:M} For any vectors $\xi$ and $\zeta$ the unrestricted
supremum depends only on the symplectic product $\theta$ of $\xi$ and $\zeta$
and is equal to the half of the Harper norm given by Eq.~\eqref{eq:E}:
\begin{equation}\label{eq:M}
    \mathcal{M}(\theta) = \sup_{\rho} C_\rho(\xi, \zeta) = 
    \frac{1}{2}E\left(\frac{\theta}{2\pi}\right).
\end{equation}
The supremum is attained only for \(\xi=\zeta=0\).
\end{thrm}
The function $\mathcal{M}(\theta)$ is periodic with period $2\pi$ and symmetric,
$\mathcal{M}(\theta) = \mathcal{M}(2\pi-\theta)$. It means that it is enough to
study it on the interval $[0, \pi]$ and then extend the results on the whole
real line using these relations. We usually use this fundamental interval to
formulate the properties of $\mathcal{M}(\theta)$. According to
\cite{GerholdShalit2022}, the Harper norm and thus the physicality bound
satisfies the inequality
\begin{equation}\label{eq:continuity}
 e^{-|\theta-\theta'|/4}\mathcal{M}(\theta)
 \leqslant\mathcal{M}(\theta')
 \leqslant e^{|\theta-\theta'|/4}\mathcal{M}(\theta)
\end{equation}
for all $\theta, \theta' \in \mathbb{R}$. It follows that $\mathcal{M}(\theta)$
is continuous.

Theorem~\ref{thrm:M} reduces the problem of optimizing over all multimode
quantum sates to computing the norm of a discrete operator in an
infinite-dimensional space. It decreases the complexity of determining
$\mathcal{M}(\theta)$, but still does not provide a practical way to do it. It
turns out that if $\theta/(2\pi) = p/q$ is rational, the problem can be
simplified further to a finite-dimensional one, which can be efficiently solved.

\begin{thrm}\label{thrm:Mrational}
If $\theta=2\pi p/q$ is a reduced rational fraction of $2\pi$, $\gcd(p, q)=1$,
then
\begin{equation}
    \mathcal{M}(\theta) = \lambda_{\mathrm{max}}(H_\theta),
\end{equation}
where $H_\theta$ is the symmetric $q \times q$ matrix defined as
\begin{equation}
    H_{\theta} = \tfrac{1}{2}(D_\theta + D^\dagger_\theta) + 
    \tfrac{1}{2}(S + S^\dagger).
\end{equation}
Here $D_\theta = \diag(1, e^{i\theta}, \ldots, e^{i(q-1)\theta})$ is a diagonal
matrix and
\begin{equation}
    S = 
    \begin{pmatrix}
        0 & 1 & 0 & \ldots & 0 & 0 \\
        0 & 0 & 1 & \ldots & 0 & 0 \\
        \hdotsfor{6} \\
        0 & 0 & 0 & \ldots & 0 & 1 \\
        1 & 0 & 0 & \ldots & 0 & 0
    \end{pmatrix}
\end{equation} 
is the cyclic shift matrix. The largest eigenvalue of $H_\theta$ is simple if
$q>1$.
\end{thrm}

\begin{figure}
    \includegraphics[scale=1.0]{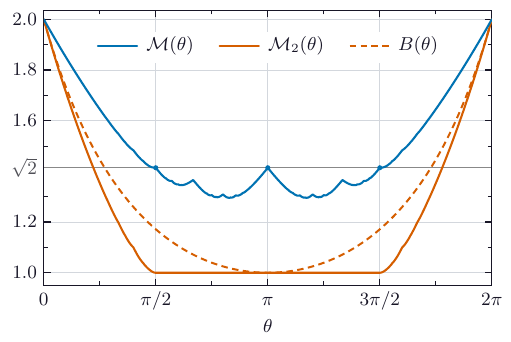}
    \caption{The physicality bound $\mathcal{M}(\theta)$, the related function
    $\mathcal{M}_2(\theta)$ and its approximation $B(\theta)$.}
    \label{fig:M}
\end{figure}

Since the set rational numbers is dense on the real line and the physicality
bound is continuous, this theorem allows one to compute $\mathcal{M}(\theta)$
for all values of the argument. The physicality bound is shown in
Fig.~\ref{fig:M}. It shows a kind of fractal behavior on $[\pi/2, \pi]$. It was
conjectured in \cite{GerholdShalit2022} that the minimum of the Harper norm
expressed by Eq.~\eqref{eq:E}, and thus $\mathcal{M}(\theta)$, is attained on an
irrational fraction of $2\pi$ given by $\theta = 2\pi(\sqrt{2}-1)$, the
so-called Silver mean conjecture. It was shown in
\cite{ShchukinVanLoock2026Harper} that this conjecture is wrong.

For $\theta = 2\pi m = 2\pi m/1$, where $m$ is integer, the matrix $H$ has size
1 and basically is just a scalar: 
\begin{equation}
    H_{2\pi m} = 
    \begin{pmatrix}
        2
    \end{pmatrix}
\end{equation}
with the largest eigenvalue $2$. For $\theta=\pi$, which corresponds to
$p/q=1/2$, the matrix $H_\pi$ reads as
\begin{equation}\label{eq:Hpi}
    H_\pi = 
    \begin{pmatrix}
        1 & 1 \\
        1 & -1
    \end{pmatrix}.
\end{equation} 
The largest eigenvalue of this matrix is easy to compute:
\begin{equation}
    \mathcal{M}(\pi) = \sqrt{2}.
\end{equation}
For $\theta=\pi/2$, which corresponds to $p/q=1/4$, the matrix is given by
\begin{equation}
    H_{\pi/2} =
    \begin{pmatrix}
        1 & \tfrac12 & 0 & \tfrac12 \\
        \tfrac12 & 0 & \tfrac12 & 0 \\
        0 & \tfrac12 & -1 & 0 \\
        \tfrac12 & 0 & \tfrac12 & 0
    \end{pmatrix}.
\end{equation}
Its largest eigenvalue turns to be also $\sqrt{2}$, so we obtain the equality
\begin{equation}\label{eq:MpiMpi2}
    \mathcal{M}(\pi/2) = \mathcal{M}(\pi) = \sqrt{2}.
\end{equation}
This relation is visualized in Fig.~\ref{fig:M} by the gray line. Our conjecture
is that there is no other pair of rationals on $[0, \pi]$ that have equal values
of the physicality bound.

The supremum in Eq.~\eqref{eq:M} is attained only in the trivial case, and in
this case any state is optimal. For $\theta\ne0$ it is not attained. To
construct physical states that approach to the supremum, we first construct
non-physical, ideal GKP state that attain the supremum. Given a positive
rational fraction $\theta = 2\pi p/q$, define
\begin{equation}\label{eq:jGKP}
    |j_{\mathrm{GKP}}\rangle = \sum_{k\in\mathbb{Z}} \bigl|x=\tfrac{2\pi}{\sqrt{\theta}}k - 
    \sqrt{\theta}j\bigr\rangle,
\end{equation}
where $j = 0, \ldots, q-1$. A single-mode instance of the general optimization
problem expressed by Eq.~\eqref{eq:M} reads as
\begin{equation}\label{eq:MUV}
    \mathcal{M}(\theta) = \sup_\rho 
    |\langle U_\theta \rangle| + |\langle V_\theta \rangle|,
\end{equation}
where the supremum is over all single-mode quantum states. The states
\eqref{eq:jGKP} are the eigenstates of $U_\theta$:
\begin{equation}\label{eq:GKPclock}
    U_\theta|j_{\mathrm{GKP}}\rangle = 
    e^{-ij\theta}|j_{\mathrm{GKP}}\rangle,
\end{equation}
and are cyclically shifted by $V_\theta$:
\begin{equation}\label{eq:GKPshift}
    V_\theta|j_{\mathrm{GKP}}\rangle = 
    |(j+1 \bmod{q})_{\mathrm{GKP}}\rangle.
\end{equation}
For $q>1$, let $v = (v_0, \ldots, v_{q-1})$ be the unique eigenvector of
$H_\theta$ corresponding to the maximal eigenvalue. Then the state
\begin{equation}
    \sum^{q-1}_{j=0} v_j |j_{\mathrm{GKP}}\rangle
\end{equation}
attains $\mathcal{M}(\theta)$. This state satisfies the condition
\begin{equation}\label{eq:U=V}
    \langle U_\theta\rangle = 
    \langle V_\theta\rangle = 
    \mathcal{M}_\theta/2.
\end{equation}
For example, for $H_\pi$ is given by Eq.~\eqref{eq:Hpi} and its top eigenvector
is $(\cos(\pi/8), \sin(\pi/8))$. The state that attains
$\mathcal{M}(\pi)=\sqrt{2}$ is thus
\begin{equation}
    \cos\bigl(\tfrac{\pi}{8}\bigr)|0_{\mathrm{GKP}}\rangle + 
    \sin\bigl(\tfrac{\pi}{8}\bigr)|1_{\mathrm{GKP}}\rangle.
\end{equation}
For $\theta=2\pi m$, where $m$ is a positive integer, the states \eqref{eq:jGKP}
reduces to the single state
\begin{equation}
    |0_{\mathrm{GKP}}\rangle = \sum_{k\in\mathbb{Z}}\bigl|x=\sqrt{\tfrac{2\pi}{m}}k\bigr\rangle.
\end{equation}
It is a common eigenstate of $U_{2\pi m}$ and $V_{2\pi m}$ with eigenvalue $1$,
so for this state we have
\begin{equation}
    \langle U_{2\pi m}\rangle = 
    \langle V_{2\pi m}\rangle = 
    1,
\end{equation}
and this state attains $\mathcal{M}(2\pi m) = 2$. For a negative $\theta$ we
consider the operators
\begin{equation}\label{eq:UVnegative}
    U_\theta = e^{i\sqrt{|\theta|}x}, \quad
    V_\theta = e^{-i\sqrt{|\theta|}p},
\end{equation}
and use the similar construction of the states. We can obtain physical states
that approach the supremum by applying the damping $e^{-\epsilon \hat{n}}$ to
these ideal states, where $\hat{n}$ is the photon-number operator and a real
parameter $\epsilon>0$. The damped states are physical and for sufficiently
small $\epsilon$ the sum on the right-hand in Eq.~\eqref{eq:MUV} for them is
arbitrary close to $\mathcal{M}(\theta)$.

\begin{figure}[ht]
    \includegraphics[scale=1.0]{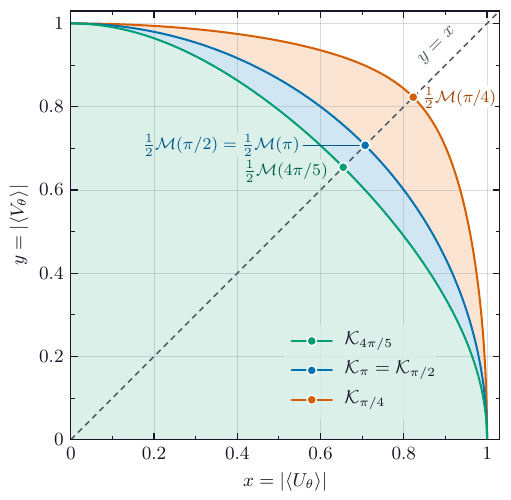}
    \caption{The sets $\mathcal{K}_\theta$ for some $\theta$.}
    \label{fig:K}
\end{figure}

There is a geometric characterization of the physicality bound. Define the set
\begin{equation}
\mathcal{K}_\theta=
\overline{\left\{\bigl(|\operatorname{Tr}(\rho U_\theta)|,\,
    |\operatorname{Tr}(\rho V_\theta)|\bigr):
    \rho\succcurlyeq0,\ \operatorname{Tr}\rho=1\right\}}.
\end{equation}
It is the set of all possible pairs $(|\langle U_\theta\rangle|, |\langle
V_\theta\rangle|)$. According to Eq.~\eqref{eq:U=V}, the intersection point of
the line $y=x$ with the boundary of $\mathcal{K}_\theta$ (other than the origin)
determines $\mathcal{M}(\theta)$. This is illustrated in Fig.~\ref{fig:K}.

In the next section we will need a closely related quantity defined as
\begin{equation}
    \mathcal{M}_2(\theta) = \sup_\rho 
    |\tr(\rho W_\xi)|^2 + |\tr(\rho W_\zeta)|^2,
\end{equation}
which also depends only on the symplectic product $\theta$ of $\xi$ and $\zeta$.
When $\theta$ is a rational fraction of $2\pi$, it can be computed in much the
same way as $\mathcal{M}(\theta)$, though the details are a bit more involved.

\begin{thrm}\label{thrm:M2}
If $\theta=2\pi p/q$ is a reduced rational fraction of $2\pi$, $\gcd(p, q)=1$,
then
\begin{equation}\label{eq:M2}
    \mathcal{M}_2(\theta) = \max_{0\leqslant\phi\leqslant\pi/2}
    \lambda^2_{\mathrm{max}}(H_\theta(\cos\phi, \sin\phi)),
\end{equation}
where $H_\theta(\lambda, \mu)$ is a $q \times q$ symmetric matrix defined as
\begin{equation}
    H_\theta(\lambda, \mu) = \frac{\lambda}{2}(D_\theta + D^\dagger_\theta) + 
    \frac{\mu}{2}(S + S^\dagger).
\end{equation}
For any $\phi\in[0, \pi/2]$ the largest eigenvalue of this matrix is simple if
$q>1$.
\end{thrm}

For $\theta=\pi$ we have
\begin{equation}
    H_\pi(\lambda, \mu) = 
    \begin{pmatrix}
        \lambda & \mu \\
        \mu & -\lambda
    \end{pmatrix}.
\end{equation}
The largest eigenvalue of this matrix is $\sqrt{\lambda^2+\mu^2}$, and from
Eq.~\eqref{eq:M2} we derive
\begin{equation}
    \mathcal{M}_2(\pi) = 1.
\end{equation}
For $\theta=\pi/2$ the corresponding matrix is given by
\begin{equation}
    H_{\pi/2}(\lambda, \mu) = 
    \begin{pmatrix}
        \lambda & \tfrac{\mu}{2} & 0 & \tfrac{\mu}{2} \\
        \tfrac{\mu}{2} & 0 & \tfrac{\mu}{2} & 0 \\
        0 & \tfrac{\mu}{2} & -\lambda & \tfrac{\mu}{2} \\
        \tfrac{\mu}{2} & 0 & \tfrac{\mu}{2} & 0
    \end{pmatrix}.
\end{equation}
The largest eigenvalue of this matrix turns out to be the same,
$\sqrt{\lambda^2+\mu^2}$, so we derive the relation similar to
Eq.~\eqref{eq:MpiMpi2}
\begin{equation}
    \mathcal{M}_2(\pi/2) = \mathcal{M}_2(\pi) = 1.
\end{equation}
The plot of $\mathcal{M}_2(\theta)$ is shown in Fig.~\ref{fig:M}. 

\begin{thrm}\label{thrm:M2plateau}
The function $\mathcal{M}_2(\theta)$ has plateau on the interval $[\pi/2, \pi]$:
\begin{equation}
    \mathcal{M}_2(\theta) = 1, \quad \theta \in [\pi/2, \pi].
\end{equation}
For $\theta \in [0, \pi/2)$ we have strict inequality $\mathcal{M}_2(\theta) >
1$.
\end{thrm}

In Ref.~\cite{PhysRevA.93.022109} the following inequality was obtained:
\begin{equation}
    |\tr(\rho W_\xi)|^2 + |\tr(\rho W_\zeta)|^2 \leqslant \frac{2}{1+|\sin(\theta/2)|}.
\end{equation}
Denoting the right-hand side by $B(\theta)$, it is shown in Fig.~\ref{fig:M} by
the dashed line. We see that this inequality is tight only if the simplectic
product $\theta$ is an integer multiple of $\pi$. This bound also does not
reflect the existence of the plateau.

The states that attain the supremum in Eq.~\eqref{eq:M2} can be obtained in the
same way as for Eq.~\eqref{eq:M}. Let $\phi_*$ be the angle on which the optimum
in Eq.~\eqref{eq:M2} is attained (which may not be unique) and $v_* = (v^*_0,
\ldots, v^*_{q-1})$ is the top eigenvector of $H_\theta(\cos\phi_*,
\sin\phi_*)$. The ideal state
\begin{equation}
    \sum^{q-1}_{j=0} v^*_j |j_{\mathrm{GKP}}\rangle
\end{equation}
delivers the value $\mathcal{M}_2(\theta)$. Physical states approaching the
supremum can be obtained by dumping these ideal states.

\section{Separability bound}

Divide the $n$ modes of a given $n$-mode state into two groups $A$ and $B$, one
consisting of $k$ modes and the other of $n-k$ modes. It is possible to compute
the maximum of $C_\rho(\xi, \zeta)$ over the set of all $A|B$-separable states,
which we denote as $\mathrm{Sep}(A|B)$. Denote 
\begin{equation}
    \xi = (\xi_A, \xi_B), \quad \zeta = (\zeta_A, \zeta_B),
\end{equation}
where the letter denotes the components of the vector belonging to the
corresponding group. It is just a convenient notation, the modes of different
parts can intervene.

\begin{thrm}\label{thrm:S}
For any vectors $\xi$ and $\zeta$ the supremum over $A|B$-separable states
depends only on the two local symplectic products $\theta_A = \xi^{\mathsf T}_A
J\zeta_A$ and $\theta_B = \xi^{\mathsf T}_B J\zeta_B$:
\begin{equation}\label{eq:S}
    \sup_{\rho \in \mathrm{Sep}(A|B)} C_\rho(\xi, \zeta) = \mathcal{S}(\theta_A, \theta_B).
\end{equation}
It is continuous and periodic with period $2\pi$. If both $\theta_A$ and
$\theta_B$ are rational fractions of $2\pi$, the separability bound
$\mathcal{S}(\theta_A, \theta_B)$ is an algebraic number.
\end{thrm}

\begin{figure*}
    \includegraphics[scale=1.0]{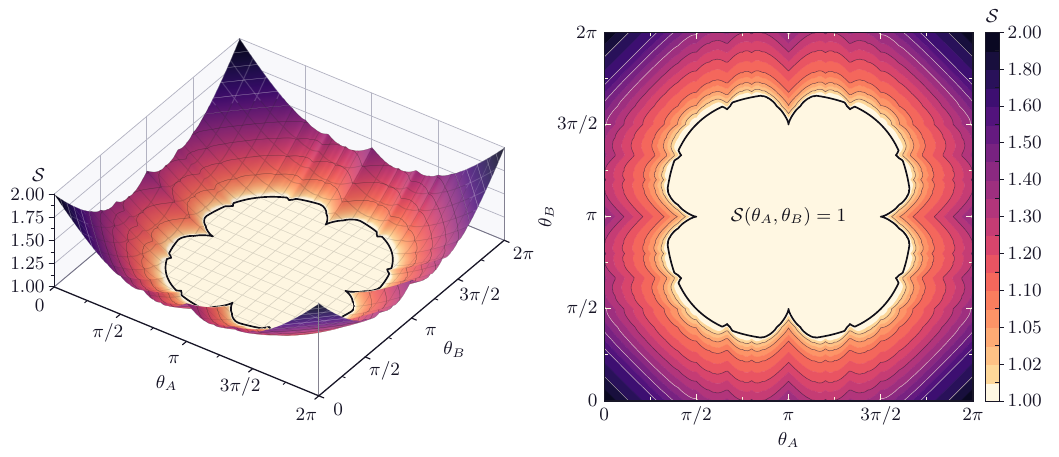}
    \caption{The separability bound $\mathcal{S}(\theta_A, \theta_B)$.}
    \label{fig:S}
\end{figure*}

The separability bound satisfies the inequality similar to
Eq.~\eqref{eq:continuity} for he physicality bound
\begin{equation}\label{eq:Scontinuity}
    e^{-\delta/4}\mathcal{S}(\theta_A,\theta_B)
    \leqslant\mathcal{S}(\theta'_A,\theta'_B)
    \leqslant e^{\delta/4}\mathcal{S}(\theta_A,\theta_B),
\end{equation}
where $\delta = |\theta'_A-\theta_A|+|\theta'_B-\theta_B|$, which proves
continuity. Since $C_\rho(\xi,\zeta)$ is convex and continuous in $\rho$, it
suffices to consider product states in Eq.~\eqref{eq:S}. For $j=A,B$, let
$x_j=|\tr(\rho_j W_{\xi_j})|$ and $y_j=|\tr(\rho_j W_{\zeta_j})|$. The Weyl
operators factorize across the partition, giving
\begin{equation}
    C_{\rho_A\otimes\rho_B}(\xi,\zeta)=x_Ax_B+y_Ay_B.
\end{equation}
Since the supremum depends only on $\theta_A$ and $\theta_B$, we may use the
single-mode representatives $U_{\theta_j}$ and $V_{\theta_j}$ on each side. The
two local states vary independently, and taking the closures in the definition
of $\mathcal{K}_\theta$ gives
\begin{equation}\label{eq:Sgeom}
    \mathcal{S}(\theta_A,\theta_B)=
    \max_{\substack{(x_A,y_A)\in\mathcal{K}_{\theta_A}\\
                    (x_B,y_B)\in\mathcal{K}_{\theta_B}}}
    (x_Ax_B+y_Ay_B).
\end{equation}
For a rational fraction $\theta$ of $2\pi$ and $\lambda, \mu \geqslant 0$ define
the support function of $\mathcal{K}_\theta$ via
\begin{equation}\label{eq:Sharper}
    h_\theta(\lambda,\mu)=
    \max_{(x,y)\in\mathcal{K}_\theta}(\lambda x+\mu y) =
    \lambda_{\mathrm{max}}\bigl(H_\theta(\lambda,\mu)\bigr).
\end{equation}
Maximizing first over $(x_B,y_B)$ in
Eq.~\eqref{eq:Sgeom} gives
\begin{equation}\label{eq:Ssupport}
    \mathcal{S}(\theta_A,\theta_B)=
    \max_{(x,y)\in\mathcal{K}_{\theta_A}}h_{\theta_B}(x,y),
\end{equation}
and a similar relation with $A$ and $B$ swapped. For equal local symplectic
products, $\theta_A=\theta_B=\theta$, we have the following relation:
\begin{equation}\label{eq:Sequal}
    \mathcal{S}(\theta,\theta)=
    \max_{(x,y)\in\mathcal{K}_\theta}(x^2+y^2)=\mathcal{M}_2(\theta).
\end{equation}
If one local symplectic product vanishes, $\mathcal{K}_0=\{(1,1)\}$
gives the physicality bound
\begin{equation}\label{eq:Szero}
    \mathcal{S}(0,\theta)=\mathcal{S}(\theta,0)
    =h_\theta(1,1)=\mathcal{M}(\theta).
\end{equation}
For arbitrary local symplectic products we have
\begin{equation}\label{eq:Sbounds}
    1\leqslant\mathcal{S}(\theta_A,\theta_B)\leqslant
    \sqrt{\mathcal{M}_2(\theta_A)\mathcal{M}_2(\theta_B)}.
\end{equation}
Setting $x_A=x_B=1$ in Eq.~\eqref{eq:Sgeom} gives the lower bound.
The upper bound follows from the Cauchy--Schwarz inequality.
By Theorem~\ref{thrm:M2plateau}, the bounds coincide on an entire square,
giving the plateau
\begin{equation}\label{eq:Splateau}
    \mathcal{S}(\theta_A,\theta_B)=1,\quad
    (\theta_A,\theta_B)\in[\pi/2,\pi]^2.
\end{equation}
The separability bound is shown in Fig.~\ref{fig:S}. As one can see, the plateau
$\mathcal{S}=1$ is strictly larger than this square.

If one local symplectic product equals $\pi/2$ or $\pi$, the upper bound in
Eq.~\eqref{eq:Sbounds} is saturated for every value of the other. To see this,
let $\alpha\in\{\pi/2,\pi\}$. Since $\mathcal{M}_2(\alpha)=1$,
$\mathcal{K}_\alpha$ lies in the closed unit disk. We show that it contains the
entire unit quarter-circle in the first quadrant. For
$0\leqslant\phi\leqslant\pi/2$, set $c=\cos(\phi/2)$ and $s=\sin(\phi/2)$. In
the ideal GKP basis of Eq.~\eqref{eq:jGKP}, consider the superpositions with
normalized coefficient vectors
\begin{equation}
    v_{\pi/2}=(c^2,cs,s^2,cs),\qquad v_\pi=(c,s).
\end{equation}
Let $\langle\cdot\rangle_\epsilon$ denote the expectation value after
applying $e^{-\epsilon\hat{n}}$ to the corresponding superposition and
normalizing it. The diagonal action of $U_\alpha$ and the cyclic shift
by $V_\alpha$ give, in both cases
\begin{equation}
    \lim_{\epsilon\to0^+}
    \bigl(\langle U_\alpha\rangle_\epsilon,
          \langle V_\alpha\rangle_\epsilon\bigr)
    =(c^2-s^2,2cs).
\end{equation}
Thus $(\cos\phi,\sin\phi)\in\mathcal{K}_\alpha$ for every $\phi$ in the given
interval. It follows that for $x,y\geqslant0$ we have the identities
\begin{equation}\label{eq:KsupportQuarter}
    h_{\pi/2}(x,y)=h_\pi(x,y)=\sqrt{x^2+y^2}.
\end{equation}
Interchanging $A$ and $B$ in Eq.~\eqref{eq:Ssupport} therefore reduces
the computation of $\mathcal{S}(\alpha,\theta)$ to maximizing
$\sqrt{x^2+y^2}$ over $\mathcal{K}_\theta$. By Eq.~\eqref{eq:Sequal},
we obtain for all $\theta\in\mathbb{R}$
\begin{equation}\label{eq:Squarter}
    \mathcal{S}(\pi/2,\theta)=\mathcal{S}(\pi,\theta)
    =\sqrt{\mathcal{M}_2(\theta)}=\sqrt{\mathcal{S}(\theta,\theta)}.
\end{equation}
It shows that if one local symplectic product belongs to the set $\{0, \pi/2,
\pi\}$, then the separability bound can be expressed in terms of the physicality
bounds $\mathcal{M}$ or $\mathcal{M}_2$.

\subsection{Polynomial equations for the optimal GKP states}

For $X=A,B$, write $\theta_X=2\pi p_X/q_X$ in lowest terms and assume that they
are non-zero. We seek real $a_j,b_k$ such that the ideal product state
\begin{equation}\label{eq:Sgkp}
    |\Psi\rangle=
    \sum_{j=0}^{q_A-1} a_j |j_{\mathrm{GKP}}\rangle_A \otimes 
    \sum_{k=0}^{q_B-1} b_k |k_{\mathrm{GKP}}\rangle_B
    \equiv
    |\psi_A\rangle \otimes |\psi_B\rangle
\end{equation}
attains $\mathcal{S}(\theta_A,\theta_B)$. We use Eq.~\eqref{eq:jGKP}
with $|\theta_X|$ on each side. 

Read $j,k$ modulo $q_A,q_B$, respectively. Let $u_X,v_X$ be the real parts of
the local Weyl expectation values in the limit of vanishing damping. The action
of the Weyl operators reads as
\begin{equation}\label{eq:Smoments}
        \begin{aligned}
            u_A&=\textstyle\sum_j a_j^2\cos(j\theta_A), &
            u_B&=\textstyle\sum_k b_k^2\cos(k\theta_B),\\
            v_A&=\textstyle\sum_j a_j a_{j+1}, &
            v_B&=\textstyle\sum_k b_k b_{k+1}.
        \end{aligned}
\end{equation}
We also add the normalization condition
\begin{equation}
    \sum_j a_j^2=\sum_k b_k^2=1.
\end{equation}
The Harper equations are coupled through the local moments and require a common
eigenvalue $s$
\begin{equation}\label{eq:Scoupled}
    \begin{aligned}
        u_B\cos(j\theta_A)a_j+
        \tfrac{v_B}{2}(a_{j-1}+a_{j+1})&=s a_j,\\
        u_A\cos(k\theta_B)b_k+
        \tfrac{v_A}{2}(b_{k-1}+b_{k+1})&=s b_k.
    \end{aligned}
\end{equation}
The largest $s$ admitting a real solution of
Eqs.~\eqref{eq:Smoments}--\eqref{eq:Scoupled} is
$\mathcal{S}(\theta_A,\theta_B)$. Multiplying the first equation in
\eqref{eq:Scoupled} by $a_j$ and summing over $j$ gives
\begin{equation}\label{eq:Sreal}
    s=u_Au_B+v_Av_B\leqslant x_Ax_B+y_Ay_B
    \leqslant\mathcal{S}(\theta_A,\theta_B),
\end{equation}
where $x_X,y_X$ are $|\langle U_{\theta_X}\rangle|$ and $|\langle
V_{\theta_X}\rangle|$ computed on $|\psi_X\rangle$.

Keeping $u_X,v_X$ as unknowns makes Eqs.~\eqref{eq:Smoments}--\eqref{eq:Scoupled}
polynomial equations of degree at most two. Their coefficients are algebraic
since $e^{i\theta_X}$ is a root of unity. By the Tarski--Seidenberg
theorem~\cite[Theorem~2.76]{BasuPollackRoy2006}, the set of feasible $s$
is semialgebraic over the real algebraic numbers. Its maximum is therefore
algebraic.

For arbitrary real $\theta_A,\theta_B$ we can strengthen the lower
bound in Eq.~\eqref{eq:Sbounds}. Choose $(x_X,y_X)\in\mathcal{K}_{\theta_X}$
with 
\begin{equation}
    x_X+y_X=\mathcal{M}(\theta_X)    
\end{equation}
for $X=A,B$. By symmetry, $(y_B,x_B)$ also belongs to $\mathcal{K}_{\theta_B}$.
Hence both $x_Ax_B+y_Ay_B$ and $x_Ay_B+y_Ax_B$ are at most
$\mathcal{S}(\theta_A,\theta_B)$ by Eq.~\eqref{eq:Sgeom}. Taking their average
and using Eq.~\eqref{eq:Sbounds} gives
\begin{equation}\label{eq:Sdiagonal}
    \mathcal{S}(\theta_A,\theta_B)\geqslant
    \max\bigl\{1,\tfrac12\mathcal{M}(\theta_A)\mathcal{M}(\theta_B)\bigr\}.
\end{equation}
When both $\theta_X/(2\pi)$ are rational, the top eigenvectors of the unweighted
matrices $H_{\theta_A}$ and $H_{\theta_B}$ solve
Eqs.~\eqref{eq:Smoments}--\eqref{eq:Scoupled} with $s$ equal to the second term
in the maximum. Indeed, Eq.~\eqref{eq:U=V} gives
$u_X=v_X=\mathcal{M}(\theta_X)/2$ on each side.

As an example, we show how to compute $\mathcal{S}(\pi/3,\pi)$, where $q_A=6$
and $q_B=2$. Writing $u=u_B$ and $v=v_B$, we obtain from Eq.~\eqref{eq:Smoments}
\begin{equation}\label{eq:Ssixmoments}
    u=b_0^2-b_1^2,\qquad v=2b_0b_1,\qquad u^2+v^2=1.
\end{equation}
The equation $H_\pi(u_A,v_A)b=sb$ then gives $u_A=su$ and $v_A=sv$.
On side $A$ we require $H_{\pi/3}(u,v)a=sa$, where
\begin{equation}\label{eq:Ssixmatrix}
    H_{\pi/3}(u,v)=\frac12
    \begin{pmatrix}
        2u&v&0&0&0&v\\
        v&u&v&0&0&0\\
        0&v&-u&v&0&0\\
        0&0&v&-2u&v&0\\
        0&0&0&v&-u&v\\
        v&0&0&0&v&u
    \end{pmatrix}.
\end{equation}
Splitting the matrix into its odd and even sectors under the reflection
$j\mapsto -j\bmod 6$ and using $u^2+v^2=1$, we obtain the factored
characteristic equation
\begin{equation}\label{eq:Ssixpoly}
    (4s^2-1)(4s^4-5s^2+1-3u^2v^2)=0.
\end{equation}
For $s>1$, only the larger root in $s^2$ contributes. Since
$u^2v^2\leqslant1/4$, we have
\begin{equation}\label{eq:Ssixupper}
    s^2=\frac{5+\sqrt{9+48u^2v^2}}8
    \leqslant\frac{5+\sqrt{21}}8\equiv s_*^2.
\end{equation}

To attain this bound, take $b=(\cos(\pi/8),\sin(\pi/8))$, so that
$u=v=1/\sqrt2$. Then $H_{\pi/3}(u,v)=H_{\pi/3}/\sqrt2$ and the largest
root of Eq.~\eqref{eq:Ssixpoly} is $s_*>0$. Hence
$m=\mathcal{M}(\pi/3)=\sqrt2\,s_*$. The corresponding normalized
eigenvector is
\begin{equation}\label{eq:Ssixvector}
    a=\frac1N(1,x,y,z,y,x),
\end{equation}
where $x=m-1$, $y=m(2m-3)$, $z=y/(m+1)$ and $N^2=1+2x^2+2y^2+z^2$. Indeed, the rows $j=0,1,3$ of
$H_{\pi/3}a=ma$ determine $x,y,z$, respectively. By reflection
symmetry, the only remaining equation is $x+z=(2m+1)y$, which
reduces to $4m^4-10m^2+1=0$ and holds by Eq.~\eqref{eq:Ssixpoly}.

Equation~\eqref{eq:U=V} gives $u_A=v_A=m/2=s_*/\sqrt2$, so the
equation on side $B$ also holds. Thus the lower bound in
Eq.~\eqref{eq:Sdiagonal} is saturated and, since
$\mathcal{M}(\pi)=\sqrt2$, we obtain
\begin{equation*}
    \mathcal{S}(\pi/3,\pi)
    =\tfrac12\mathcal{M}(\pi/3)\mathcal{M}(\pi)
    =\frac{\sqrt7+\sqrt3}{4}\simeq1.09445.
\end{equation*}
This is the largest real root of $16s^4-20s^2+1=0$.

We now construct an example where the strict inequality in
Eq.~\eqref{eq:Sdiagonal} holds. Consider now $\theta_A=2\pi/5$ and
$\theta_B=3\pi/5$, so that $q_A=5$ and $q_B=10$. Denote the value obtained from
the two diagonal points by $D=\mathcal{M}(\theta_A)\mathcal{M}(\theta_B)/2$. To
prove that $\mathcal{S}(\theta_A,\theta_B)>\max\{1,D\}$, it suffices to exhibit
one product state whose value exceeds both $1$ and an upper bound on $D$.

In Eq.~\eqref{eq:Sgkp} take the normalized trial vectors
\begin{equation}\label{eq:SstrictTrial}
    \begin{aligned}
        a&=(6,1,0,0,1)/\sqrt{38},\\
        b&=(8,1,0,0,0,0,0,0,0,1)/\sqrt{66}.
    \end{aligned}
\end{equation}
On each side only the indices $0,\pm1$ occur. The two equal coefficients at
$\pm1$ cancel the imaginary parts of the diagonal Weyl average. The shift
average receives two equal contributions, from the pairs $(-1,0)$ and $(0,1)$.
Setting $c=\cos(2\pi/5)=-\cos(3\pi/5)=(\sqrt5-1)/4$, we thus obtain from
Eq.~\eqref{eq:Smoments} the equalities
\begin{equation}\label{eq:SstrictMoments}
    \begin{aligned}
        (u_A,v_A)&=\tfrac1{38}(36+2c,12),\\
        (u_B,v_B)&=\tfrac1{66}(64-2c,16).
    \end{aligned}
\end{equation}
All four averages are positive. Their scalar product gives the
value $C_0$ of Eq.~\eqref{eq:C} in the limit of vanishing damping
\begin{equation}\label{eq:SstrictValue}
    \begin{aligned}
        C_0&=\frac{(36+2c)(64-2c)+12\cdot16}{38\cdot66}\\
           &=\frac{4961+29\sqrt5}{5016}>1.00196.
    \end{aligned}
\end{equation}
To bound $D$ from above, we use a positive comparison vector $w$
for each unweighted Harper matrix. Define
\begin{equation}\label{eq:SstrictRatios}
    R_j=\frac{(H_\theta w)_j}{w_j}
    =\cos(j\theta)+\frac{w_{j-1}+w_{j+1}}{2w_j}.
\end{equation}
If $R_j\leqslant L$ for all $j$, then $H_\theta w\leqslant Lw$
componentwise. The matrix $H_\theta+I$ is nonnegative and
irreducible, so $H_\theta$ has a positive top eigenvector $p$.
By symmetry of $H_\theta$ we have
\begin{equation}
    \mathcal{M}(\theta)p^{\mathsf T}w
    =p^{\mathsf T}H_\theta w\leqslant Lp^{\mathsf T}w.
\end{equation}
Since $p^{\mathsf T}w>0$, this proves $\mathcal{M}(\theta)\leqslant L$.

To obtain a tight upper bound, one can approximate the positive
top eigenvector by a rational vector and clear the denominators.
The bound itself only requires checking the ratios in
Eq.~\eqref{eq:SstrictRatios}. We use
\begin{equation}\label{eq:SstrictComparison}
    \begin{aligned}
        w_A&=(89,43,12,12,43),\\
        w_B&=(180,63,29,62,38,17,38,62,29,63).
    \end{aligned}
\end{equation}
For instance, on side $A$ the ratio at $j=1$ is
$c+(89+12)/(2\cdot43)$. Reflection symmetry gives $R_{-j}=R_j$.
Writing $d=\cos(\pi/5)=(\sqrt5+1)/4$, we obtain all distinct ratios
in the following table.
\begin{equation*}
    \begin{array}{c@{\qquad}c@{\qquad}c}
        j & R_j\ \text{on } A & R_j\ \text{on } B\\ \hline
        0 & 132/89    & 27/20\\
        1 & 101/86+c  & 209/126-c\\
        2 & 55/24-d   & 125/58-d\\
        3 &           & 67/124+d\\
        4 &           & 79/76+c\\
        5 &           & 21/17
    \end{array}
\end{equation*}
The bounds $2.236<\sqrt5<2.237$ suffice to check that the largest
entries are $101/86+c<1.484$ on $A$ and $27/20=1.350$ on $B$.
These bound $\mathcal{M}(2\pi/5)$ and $\mathcal{M}(3\pi/5)$,
respectively. Together with Eq.~\eqref{eq:SstrictValue} this proves
\begin{equation}\label{eq:Sstrict}
    \begin{aligned}
        \max\{1,D\}&\leqslant\tfrac12(1.484)(1.350)=1.0017\\
        &<C_0\leqslant\mathcal{S}(2\pi/5,3\pi/5).
    \end{aligned}
\end{equation}

The value of $\mathcal{S}(2\pi/5,3\pi/5)$ can be computed numerically and reads
as
\begin{equation}\label{eq:SstrictMax}
    \begin{split}
        \mathcal{S}(2\pi/5,3\pi/5)&\simeq1.004167840414718,\\
        D&\simeq1.000502700465702.
    \end{split}
\end{equation}
It is an algebraic number of degree 156. Its minimal polynomial has 79 nonzero
coefficients, the longest of which having 103 digits. These two examples
illustrate that the inequality in Eq.~\eqref{eq:Sdiagonal} can be strict and
non-strict. Moreover, even for simple rational local symplectic products the
minimal polynomial of the corresponding separability bound might have large
degree and huge coefficients.

\subsection{Beam-splitter states}\label{sec:BS}

The diagonal of the separability bound has a single-mode interpretation. Van
Herstraeten and Cerf~\cite{VanHerstraetenCerf2021} introduced
\emph{beam-splitter states} as a class of states with nonnegative Wigner
functions. A single-mode state $\rho$ belongs to this class, denoted by
$\mathrm{BS}$, if it can be obtained by sending a product state
$\rho_A\otimes\rho_B$ through a balanced beam splitter $U_{1/2}$ and tracing out
one output mode
\begin{equation}\label{eq:BSstate}
    \rho=\tr_B\bigl[U_{1/2}(\rho_A\otimes\rho_B)U_{1/2}^\dagger\bigr].
\end{equation}
Here $\rho_A$ and $\rho_B$ are arbitrary single-mode states.

\begin{thrm}\label{thrm:B}
For $\xi,\zeta\in\mathbb R^2$ with $\theta=\xi^{\mathsf T}J\zeta$, the
supremum over beam-splitter states is
\begin{equation}\label{eq:B}
    \mathcal B(\theta)
    \equiv\sup_{\rho\in\mathrm{BS}} C_\rho(\xi,\zeta)
    =\mathcal S(\theta/2,\theta/2)=\mathcal M_2(\theta/2).
\end{equation}
The supremum is unchanged if we restrict the inputs to two identical
copies of a single-mode state or allow arbitrary separable inputs.
\end{thrm}

We take $(r_A+r_B)/\sqrt2$ as the quadratures of the retained mode.
For any $u\in\mathbb R^2$ this gives
\begin{equation}\label{eq:BSWeyl}
    U_{1/2}^\dagger(W_u\otimes I)U_{1/2}
    =W_{u/\sqrt2}\otimes W_{u/\sqrt2}.
\end{equation}
Each input mode therefore contributes the same symplectic product
$(\xi/\sqrt2)^{\mathsf T}J(\zeta/\sqrt2)=\theta/2$.
Equations~\eqref{eq:S} and~\eqref{eq:Sequal} give
$\mathcal S(\theta/2,\theta/2)=\mathcal M_2(\theta/2)$ as the supremum
over separable inputs. For $\rho_A=\rho_B=\sigma$,
Eq.~\eqref{eq:BSWeyl} gives
\begin{equation*}
    C_\rho(\xi,\zeta)=
    |\tr(\sigma W_{\xi/\sqrt2})|^2+|\tr(\sigma W_{\zeta/\sqrt2})|^2.
\end{equation*}
Taking the supremum over $\sigma$ gives $\mathcal M_2(\theta/2)$
by definition, which proves Eq.~\eqref{eq:B}.

Since $\mathcal S$ is $2\pi$-periodic in each argument,
Eq.~\eqref{eq:B} gives $\mathcal B(\theta+4\pi)=\mathcal B(\theta)$.
To see why a shift of $2\pi$ matters, put $U=W_{\xi/\sqrt2}$
and $V=W_{\zeta/\sqrt2}$. On each input mode we have
\begin{equation*}
    UV=e^{-i\theta/2}VU.
\end{equation*}
Increasing $\theta$ by $2\pi$ changes the sign of the commutation
phase on each input. At $\theta=2\pi$, for instance, $U$ and $V$
anticommute. The two minus signs cancel when we interchange
$U\otimes U$ and $V\otimes V$, so the output Weyl operators commute.

For a product input, however, each output average factorizes,
and the two input states must separately obey the uncertainty
relation of \cite{PhysRevA.93.022109}
\begin{equation*}
    |\langle U\rangle|^2+|\langle V\rangle|^2
    \leqslant\frac{2}{1+|\sin(\theta/4)|}.
\end{equation*}
By Eq.~\eqref{eq:B} the same upper bound holds for $\mathcal B(\theta)$.
At $\theta=2\pi$ it gives one, which is tight by
Theorem~\ref{thrm:M2plateau}. At $\theta=0$ and $4\pi$ the input
operators themselves commute, and both moduli can approach one
simultaneously. Thus
\begin{equation*}
    \mathcal B(0)=2,\qquad \mathcal B(2\pi)=1,\qquad
    \mathcal B(4\pi)=2.
\end{equation*}
For $0<\theta<4\pi$ the upper bound is strictly less than two,
so $4\pi$ is the smallest positive period.

\section{Example}

As an example we consider a physical approximation to the superposition of the
idealized 2-mode GKP states when through a Gaussian loss channel. The
non-physical GKP states \eqref{eq:jGKP} for $\theta=\pi$ (which corresponds to
$p=1$ and $q=2$) read as
\begin{equation}
    \ket{j_{\rm GKP}} = \sum_{k\in\mathbb Z}\ket{x=(2k+j)\sqrt\pi},
\end{equation}
where $j=0, 1$. Then we define physical approximations to these states as
\begin{equation}
    \ket{j_\epsilon} \sim e^{-\epsilon\hat n}\ket{j_{\rm GKP}}.
\end{equation}
Instead of $\epsilon\in[0, +\infty]$ it is more convenient to work with a
compact interval via the transform
\begin{equation}
    \kappa = \tanh\epsilon.
\end{equation}
Hyperbolic tangent maps the above interval one-to-one to $\kappa\in[0, 1]$. The
boundary point $\kappa=0$ ($\epsilon=0$) corresponds to the ideal, non-physical
GKP state, the other boundary point $\kappa=1$ ($\epsilon=+\infty$) corresponds
to the vacuum state.

We start with the following physical 2-mode states:
\begin{equation}\label{eq:Psi-pm}
    \ket{\Psi_{\pm,\kappa}} \sim \ket{0_\kappa}\ket{0_\kappa} \pm \ket{1_\kappa}\ket{1_\kappa}.
\end{equation}
Then we apply two loss models and compare the regions where the entanglement of
the resulting state is detected by NPT, by our optimized witness and by the
fourth-order moment condition.

\subsection{Gaussian loss}

\begin{figure*}[ht]
    \includegraphics[scale=1.0]{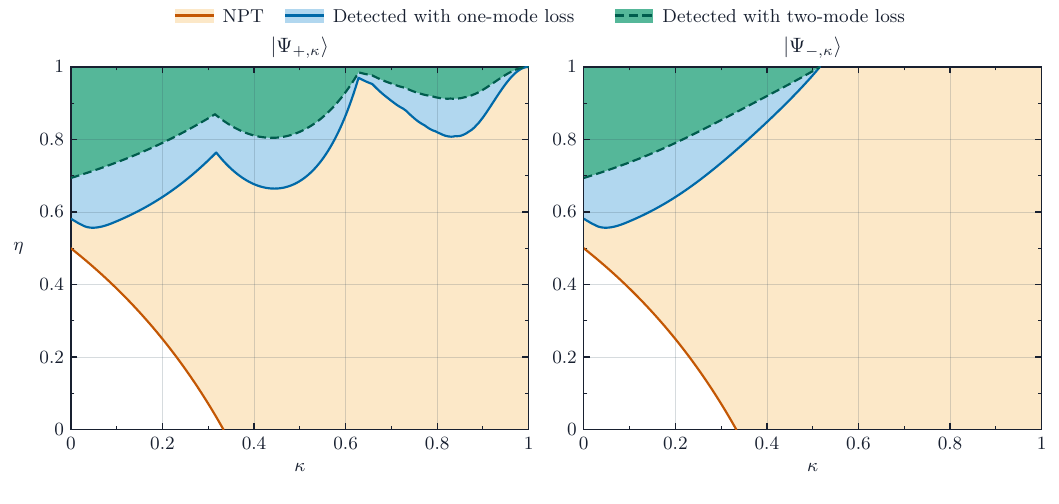}
    \caption{The regions of entanglement detection with Eq.~\eqref{eq:ent-cond}
    for the states Eq.~\eqref{eq:example}.}
    \label{fig:example}
\end{figure*}

We apply a Gaussian loss channel $\mathcal{L}_\eta$ to the states \eqref{eq:Psi-pm}. In fact, we
consider two states, when the loss channel is applied to one mode only and when
it is applied to both modes:
\begin{equation}\label{eq:example}
\begin{split}
    \rho_{\pm, 1, \kappa, \eta} &= (\mathcal{L}_\eta\otimes\id)
\bigl(\ket{\Psi_{\pm, \kappa}}\bra{\Psi_{\pm, \kappa}}\bigr), \\
    \rho_{\pm, 2, \kappa, \eta} &= (\mathcal{L}_\eta\otimes\mathcal{L}_\eta)
\bigl(\ket{\Psi_{\pm, \kappa}}\bra{\Psi_{\pm, \kappa}}\bigr).
\end{split}
\end{equation}
These states are NPT in the orange region (which does not include the line
$\kappa=1$ for the state with $+$), so they are entangled there. The bound of
the NPT region in both cases is defined by the curve
\begin{equation}\label{eq:eta-NPT}
    \eta_{\mathrm{NPT}}(\kappa) = \max\left(0, \frac{1-3\kappa}{2(1-\kappa)}\right),
\end{equation}
for $0 < \kappa < 1$. Outside the orange region both states are PPT and
separable. From Eq.~\eqref{eq:eta-NPT} it follows that 
\begin{equation}
    \lim_{\kappa\to0^+}\eta_{\mathrm{NPT}}(\kappa) = \tfrac{1}{2}, \qquad
    \eta_{\mathrm{NPT}}\left(\tfrac{1}{3}\right) = 0.
\end{equation}
For $\kappa<1/3$ the critical loss is strictly larger than zero,
$\eta_{\mathrm{NPT}}(\kappa)>0$. For $\kappa=1$ the states with $+$ are
separable for all $\eta\in[0, 1]$.

In Fig.~\ref{fig:example} we show the regions of $(\kappa, \eta)$ where the
entanglement condition \eqref{eq:ent-cond} is satisfied for some $\xi$ and
$\zeta$. To check the four detection boundaries, we compared the plotted
data with a separate calculation using code developed with AI assistance.
The numerical search determined that the boundary curve is produced by
two patterns of arguments
\begin{equation}\label{eq:patterns}
\begin{aligned}
    \xi &= (a_1, 0, a_2, 0), &\ \zeta &= (0, d_1, 0, d_2), \\
    \xi &= (a_1, -b_1, a_2, b_2), &\ \zeta &= (a_1, b_1, -a_2, b_2).
\end{aligned}
\end{equation}
In both cases, near the point $\kappa=0$ the maximum is attained at $\xi$ and
$\zeta$ given by the first line of Eq.~\eqref{eq:patterns} with
\begin{equation}
    a_1 = d_1 = \sqrt{\pi/\eta_1},  \quad
    a_2 = d_2 = \sqrt{\pi/\eta_2}.
\end{equation}
The limiting values of $\eta_1$ and $\eta_2$ must satisfy the equation
\begin{equation}\label{eq:lossThreshold}
    2\exp\left[-\frac{\pi}{4}\left(\frac{1-\eta_1}{\eta_1} + \frac{1-\eta_2}{\eta_2}\right)\right] = 
    \mathcal{S}\left(\frac{\pi}{\eta_1}, \frac{\pi}{\eta_2}\right).
\end{equation}
In the case of loss channel is applied to both modes we have $\eta_1 = \eta_2 =
\eta$ this equation read as
\begin{equation}\label{eq:S-2}
    2e^{-\pi(1-\eta)/(2\eta)} = \mathcal{S}(\pi/\eta, \pi/\eta) = 
    \mathcal{M}_2(\pi/\eta).
\end{equation}
Assuming that $\eta\in[2/3, 1]$, we obtain $2\pi-\pi/\eta \in [\pi/2, \pi]$.
Because $\mathcal{M}_2$ has plateau on $[\pi/2, \pi]$ it follows that
$\mathcal{S}(\pi/\eta, \pi/\eta)=1$ and the resulting equation \eqref{eq:S-2}
can be solved analytically
\begin{equation}\label{eq:eta-2}
    \eta_{2,*} = \frac{\pi}{\pi+2\ln 2} \simeq 0.69383.
\end{equation} 
This value lie in $[2/3, 1]$, so our assumption is consistent.

When the loss channel is applied to the first mode only, we have $\eta_1=\eta$
and $\eta_2 = 1$. The equation \eqref{eq:lossThreshold} becomes
\begin{equation}
    2e^{-\pi(1-\eta)/(4\eta)} = \mathcal{S}(\pi/\eta, \pi) = 
    \sqrt{\mathcal{M}_2(\pi/\eta)}.
\end{equation}
Here the right-hand side is not 1 at the crossing. It does not seem that there
is a closed form for the solution like in the previous case of equal losses on
both modes. Numerically, we have
\begin{equation}\label{eq:eta-1}
    \eta_{1,*} \simeq 0.58160.
\end{equation} 
These results agree with the intuition that one-mode loss can tolerate larger
losses then two-mode loss, but they do not mean that outside the region of
violation the states under study are separable. The violation of the
separability condition is sufficient for entanglement, not necessary, so outside
the blue and gree regions of the figure our test is inconclusive.

The striking difference between the state with $+$ and the state with $-$ is
that the detection disappears at
\begin{equation}
    \kappa_* \simeq 0.51574
\end{equation}
even without loss. This difference can be related to the different behavior as
$\eta\to1$. The state with $+$ tends to 2-mode vacuum while for the state with
$-$ we have
\begin{equation}
    \lim_{\kappa\to1} |\Psi_{-, \kappa}\rangle = 
    \frac{1}{\sqrt{2}}(|20\rangle + |02\rangle).
\end{equation}
This limiting state remains NPT for every \(\eta>0\).

\section{Positive partial transpose bound}\label{sec:PPT}

All states detected in Fig.~\ref{fig:example} have a negative
partial transpose. Can two Weyl averages also reveal entanglement
in a state with a positive partial transpose (PPT)? Let $\Gamma_A$
denote transposition on $A$ in the position basis and let
$\mathrm{PPT}(A|B)$ denote the set of states with
$\rho^{\Gamma_A}\succeq0$.

\begin{thrm}\label{thrm:PPT} For any $\xi = (\xi_A, \xi_B)$ and $\zeta =
(\zeta_A, \zeta_B)$, the supremum over PPT states depends only on the two local
symplectic products
\begin{equation}\label{eq:PPT}
    \sup_{\rho\in\mathrm{PPT}(A|B)} C_\rho(\xi,\zeta)
    =\mathcal P(\theta_A,\theta_B),
\end{equation}
where $\theta_A = \xi^T_A J\zeta_A$ and $\theta_B = \xi^T_B J\zeta_B$. The
function $\mathcal P$ is continuous, symmetric under interchange of the parties,
and even and $2\pi$-periodic in each argument. If both $\theta_A$ and $\theta_B$
are rational multiples of $2\pi$, then $\mathcal P(\theta_A,\theta_B)$ is
algebraic.
\end{thrm}

\begin{figure*}
    \includegraphics[scale=1.0]{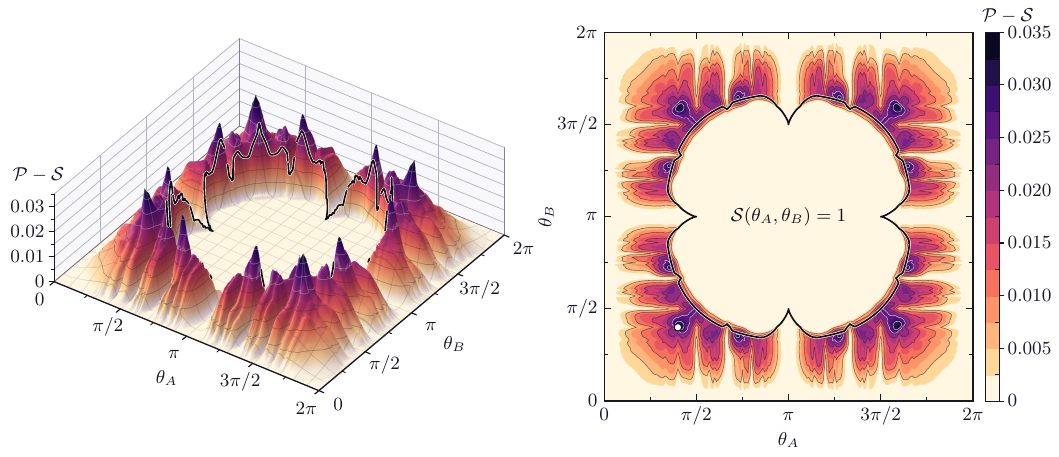}
    \caption{The difference $\mathcal P-\mathcal S$. Wherever this gap is
    positive, Eq.~\eqref{eq:ent-cond} detects some PPT entangled states. The
    black curve on the right bounds the region $\mathcal S=1$. The white dot is
    the point $(2\pi/5, 2\pi/5)$.}
    \label{fig:P}
\end{figure*}

The PPT bound satisfies the same inequality \eqref{eq:Scontinuity} as the
separability bound
\begin{equation}\label{eq:PPTcontinuity}
    e^{-\delta/4}\mathcal{P}(\theta_A,\theta_B)
    \leqslant\mathcal{P}(\theta'_A,\theta'_B)
    \leqslant e^{\delta/4}\mathcal{P}(\theta_A,\theta_B),
\end{equation}
which proves continuity of $\mathcal{P}$. A PPT state satisfies
Eq.~\eqref{eq:ent-cond} for a given pair $\xi,\zeta$ only if $\mathcal
P(\theta_A,\theta_B)>\mathcal S(\theta_A,\theta_B)$. Conversely, any positive
gap guarantees such a state, even if the supremum is not attained.
Figure~\ref{fig:P} shows the gap between $\mathcal{P}$ and $\mathcal{S}$. Any
$\xi$ and $\zeta$ with $C_\rho(\xi, \zeta)>\mathcal P(\theta_A, \theta_B)$
certifies a negative partial transpose of $\rho$. The inequality 
\begin{equation}
    \mathcal{S}(\theta_A, \theta_B)<C_\rho(\xi, \zeta)\leqslant
    \mathcal{P}(\theta_A,\theta_B)    
\end{equation}
certifies entanglement of $\rho$, but the PPT property requires an independent
check.

Transposing $A$ reverses its momenta and changes the total
symplectic product from $\theta_A+\theta_B$ to $\theta_B-\theta_A$.
Every separable state is PPT, and for a PPT state we can apply
Eq.~\eqref{eq:M} to both $\rho$ and $\rho^{\Gamma_A}$. Hence
\begin{equation}\label{eq:PPTbounds}
    \mathcal S(\theta_A,\theta_B)\leqslant\mathcal P(\theta_A,\theta_B)
    \leqslant\min\mathcal M(\theta_B\pm\theta_A).
\end{equation}
Both inequalities can be strict. If one local product is $0$
or $\pi$, however, the PPT and separability bounds coincide
\begin{equation}\label{eq:PPTpi}
\begin{split}
    \mathcal P(0,\theta)&=\mathcal S(0,\theta)=\mathcal M(\theta), \\
    \mathcal P(\pi,\theta)&=\mathcal S(\pi,\theta)
    =\sqrt{\mathcal M_2(\theta)}.
\end{split}
\end{equation}
In particular, we have
\begin{equation}\label{eq:PPTspecial}
    \mathcal{P}(\pi,\pi)=\mathcal{S}(\pi,\pi)=1.
\end{equation}
It means that the inequalities
\begin{equation}
    |\langle e^{i\sqrt{\pi}(x_A\pm x_B)} \rangle| +
    |\langle e^{i\sqrt{\pi}(p_A\pm p_B)} \rangle| \leqslant 1,
\end{equation}
which are valid for all separable states (with the same sign is chosen in both
terms), cannot be violated by PPT states. Changing one local product from $\pi$
to $\pi/2$ leaves $\mathcal S$ unchanged, Eq.~\eqref{eq:Squarter}, but it can
increase $\mathcal P$. Indeed, $\mathcal P(\pi,\pi/2)=1$, whereas 
\begin{equation}\label{eq:PPTgap}
    \mathcal P(\pi/2,\pi/2)>1=\mathcal S(\pi/2,\pi/2).
\end{equation}
As a consequence, the inequalities
\begin{equation}
    |\langle e^{i\sqrt{\pi/2}(x_A\pm x_B)} \rangle| +
    |\langle e^{i\sqrt{\pi/2}(p_A\pm p_B)} \rangle| \leqslant 1,
\end{equation}
honored by all separable states, can be violated by PPT states. Numerically, the
maximum over all PPT states is $\mathcal P(\pi/2,\pi/2)\simeq1.0276044$. The
number $\mathcal P(\pi/2,\pi/2)$ is algebraic of degree 48, and the longest
coefficient of its minimal polynomial has 21 digit. In general, the exact values
of \(\mathcal{P}\) are much more complicated to compute than the corresponding
values of $\mathcal{S}$. But not always, as the following example demonstrates:
\begin{equation}\label{eq:PPTfifthBounds}
\begin{split}
    \mathcal{P}(2\pi/5, 2\pi/5) &= \frac{8+2\sqrt{5}}{11}, \\    
    \mathcal{S}(2\pi/5, 2\pi/5) &= \frac{19+\sqrt{5}+\sqrt{110+38\sqrt{5}}}{32}.
\end{split}
\end{equation}
The difference between the two numbers $\simeq 0.03385383$. As Fig.~\ref{fig:P}
shows, this difference is close to the maximal difference between $\mathcal{P}$
and $\mathcal{S}$.

\subsection{Rational symplectic products}

Here we show how to compute $\mathcal{P}(\theta_A, \theta_B)$ in the rational
case of $\theta_X=2\pi p_X/q_X$ in lowest terms, where $X=A,B$. On $\mathbb
C^{q_X}$ define the clock and shift matrices by
\begin{equation}\label{eq:PPTclockShift}
    D_X|j\rangle_X=e^{ij\theta_X}|j\rangle_X,\qquad
    S_X|j\rangle_X=|j-1\rangle_X,
\end{equation}
with indices modulo $q_X$. Here we use quantum mechanical notation for the
standard finite-dimensional bases of $\mathbb{C}^{q_A}$ and $\mathbb{C}^{q_B}$.
The vector $\ket j_X$ has a $1$ in position $j+1$ and zeros elsewhere, since
we index the basis vectors starting from zero. For $q_X=1$ both matrices are
$1$. Similarly
\begin{equation}
|j,k\rangle=|j\rangle_A\otimes|k\rangle_B
\end{equation}
is a standard basis vector of $\mathbb C^{q_A}\otimes\mathbb C^{q_B}$.

Let $\mathcal T$ be the set of PPT density matrices on $\mathbb
C^{q_A}\otimes\mathbb C^{q_B}$. As shown in the proof of
Theorem~\ref{thrm:PPT}, the supremum in Eq.~\eqref{eq:PPT} reduces to the
finite-dimensional maximum
\begin{equation}\label{eq:PPTfinite}
    \mathcal P(\theta_A,\theta_B)
    =\max_{\sigma\in\mathcal T}\bigl(|\tr(\sigma\mathsf D)|+
    |\tr(\sigma\mathsf S)|\bigr),
\end{equation}
where $\mathsf D=D_A\otimes D_B$ and $\mathsf S=S_A\otimes S_B$.
The condition $\sigma\in\mathcal T$ is equivalent to
\begin{equation}\label{eq:PPTconstraints}
    \sigma\succeq0,\qquad \sigma^{\Gamma_A}\succeq0,\qquad
    \tr\sigma=1.
\end{equation}
In the product basis $\ket{j,k}$ we have
\begin{equation}\label{eq:PPTcoeffMoments}
    \begin{aligned}
        z_D&=\tr(\sigma\mathsf D)
        =\sum_{j=0}^{q_A-1}\sum_{k=0}^{q_B-1}e^{i(j\theta_A+k\theta_B)}\sigma_{jk,jk},\\
        z_S&=\tr(\sigma\mathsf S)
        =\sum_{j=0}^{q_A-1}\sum_{k=0}^{q_B-1}\sigma_{jk,(j-1)(k-1)}.
    \end{aligned}
\end{equation}
In this basis, the partial transpose with respect to $A$ has matrix elements
$(\sigma^{\Gamma_A})_{jk,\ell m}=\sigma_{\ell k,jm}$.

This problem can be solved numerically as follows. Apply the identity
$|z|=\max_\alpha\re(e^{i\alpha}z)$ separately to $z_D$ and $z_S$. For fixed
phases the objective is linear in $\sigma$, giving a semidefinite program of
order $N=q_A q_B$. Maximizing its value over both phases yields the maximal
value of $\mathcal P$ and a maximizing matrix $\sigma_*$.

For the algebraic method, we use the following characterization
of positive semidefinite matrices $M\in\mathbb C^{N\times N}$:
\begin{equation}\label{eq:PPTfactors}
    M\succeq0\quad\Longleftrightarrow\quad
    M=LL^\dagger\ \text{for some }L\in\mathbb C^{N\times N}.
\end{equation}
We apply this criterion to both positivity constraints in
Eq.~\eqref{eq:PPTconstraints} and substitute the traces from
Eq.~\eqref{eq:PPTcoeffMoments} for $z_D$ and $z_S$, introducing the variables
$t_X = |z_X|$. This gives
\begin{equation}\label{eq:PPTcoeffModuli}
    \begin{aligned}
        \sigma&=FF^\dagger, \quad \sigma^{\Gamma_A}=GG^\dagger, \quad \tr\sigma=1,\\
        t_D^2&=\bigl|\tr(\sigma\mathsf D)\bigr|^2, \quad t_S^2=\bigl|\tr(\sigma\mathsf S)\bigr|^2,\\
        s&=t_D+t_S.
    \end{aligned}
\end{equation}
The unknowns are the matrices $\sigma,F,G\in\mathbb C^{N\times N}$
and the real scalars $t_D,t_S,s$. For fixed $\sigma$, the
equations allow $t_r=\pm|z_r|$ for $r=D,S$. Choosing both
nonnegative roots maximizes $s$ for this $\sigma$. Hence,
by Eq.~\eqref{eq:PPTfinite}, the largest feasible value of $s$
is $\mathcal P(\theta_A,\theta_B)$.

Since both traces are linear in $\sigma$, their squared moduli
are quadratic in the real and imaginary parts of its entries.
Substituting $FF^\dagger$ for $\sigma$ in these traces would
give quartic terms. With $\sigma$ retained as an unknown,
separating real and imaginary parts in Eq.~\eqref{eq:PPTcoeffModuli}
gives a system of polynomial equations of degree at most two.
The coefficients are algebraic since $e^{i\theta_X}$ is a root
of unity.

The solution set is closed and bounded. Indeed,
$\tr(FF^\dagger)=\tr(GG^\dagger)=1$, so both factors
have unit Frobenius norm, and the equations bound all
remaining variables. By the Tarski--Seidenberg
theorem~\cite[Theorem~2.76]{BasuPollackRoy2006}, its
projection onto the $s$ axis is semialgebraic over the real
algebraic numbers. Its largest element is therefore algebraic
and can be found by real quantifier elimination. To recover
an algebraic solution, fix $s$ at this maximum and project
onto one remaining real coordinate at a time, fixing it at
a feasible endpoint before the next projection.

Solving Eq.~\eqref{eq:PPTcoeffModuli} at the maximum yields
both $\sigma_*$ and a factor $F$ with $\sigma_*=FF^\dagger$.
If only $\sigma_*$ is known, one can take the columns of $F$
to be $\sqrt{\lambda_\nu}\ket{v_\nu}$, where $\ket{v_\nu}$
form an orthonormal eigenbasis of $\sigma_*$ with eigenvalues
$\lambda_\nu$. Number the $m$ nonzero columns of $F$ from $0$ to
$m-1$ and set
\begin{equation}\label{eq:PPTcoeffEnsemble}
    w_\nu=\sum_{j=0}^{q_A-1}\sum_{k=0}^{q_B-1}|F_{jk,\nu}|^2,\quad
    \ket{\chi_\nu}=\sum_{j=0}^{q_A-1}\sum_{k=0}^{q_B-1}\frac{F_{jk,\nu}}{\sqrt{w_\nu}}\ket{j,k}.
\end{equation}
Thus $\sigma_*=\sum_{\nu=0}^{m-1} w_\nu\ket{\chi_\nu}\bra{\chi_\nu}$
with $\sum_{\nu=0}^{m-1} w_\nu=1$. The mixture is PPT even when its
individual kets are entangled.

The ideal GKP mixture uses the same weights and, for
$\theta_X\ne0$, the local substitution
\begin{equation}\label{eq:PPTGKPmap}
    \ket j_X\ \longmapsto\
    \ket{(-\mathrm{sgn}(\theta_X)j)_{\mathrm{GKP}}}_X.
\end{equation}
This choice of the sign ensures that the action of the physical operators
\(U_{\theta_X}\) and \(V_{\theta_X}\) on the GKP states coincides exactly with
the action of the matrices \(D_X\) and \(S_X\) in Eq.~\eqref{eq:PPTclockShift}.
In fact, use Eq.~\eqref{eq:jGKP} with $|\theta_X|$ and take labels modulo $q_X$.
By Eqs.~\eqref{eq:GKPclock}, \eqref{eq:GKPshift} and~\eqref{eq:UVnegative},
$U_{\theta_X}$ multiplies $\ket{k_{\mathrm{GKP}}}_X$ by $e^{-ik|\theta_X|}$,
while $V_{\theta_X}$ shifts $k$ by $\varepsilon=\mathrm{sgn}(\theta_X)$. Thus
Eq.~\eqref{eq:PPTGKPmap} reverses the labels only for $\theta_X>0$. With
$k_j=-\varepsilon j$ we recover both actions in Eq.~\eqref{eq:PPTclockShift}
\begin{equation}
    e^{-ik_j|\theta_X|}=e^{ij\theta_X},\quad
    k_j+\varepsilon=-\varepsilon(j-1)=k_{j-1},
\end{equation}
which explains a somewhat non-intuitive correspondence between mathematical
states $|j\rangle_X$ and physical states $|j_{\mathrm{GKP}}\rangle_X$ expressed
by Eq.~\eqref{eq:PPTGKPmap}.

We show how this approach works in the case of $\theta_A=\theta_B=2\pi/5$. Set
$\theta=2\pi/5$, $\omega=e^{i\theta}$ and $\varphi=(1+\sqrt5)/2$. Here
$q_A=q_B=5$, so the three matrices $\sigma,F,G$ in Eq.~\eqref{eq:PPTcoeffModuli}
have order $25$. Writing out the two traces gives the objective function
$s=t_D+t_S$ and the system
\begin{equation}\label{eq:PPTfifthSystem}
\begin{split}
    \sigma&=FF^\dagger,\quad \sigma^{\Gamma_A}=GG^\dagger,
    \quad \sum_{j,k=0}^4\sigma_{jk,jk}=1,\\
    t_D^2&=\Bigl|\sum_{j,k=0}^4\omega^{j+k}\sigma_{jk,jk}\Bigr|^2, \quad
    t_S^2=\Bigl|\sum_{j,k=0}^4\sigma_{jk,(j-1)(k-1)}\Bigr|^2.
\end{split}
\end{equation}
Indices are taken modulo five. We first reduce the two matrix
equations to order five. We then construct a solution of the
reduced system and show that no other solution gives a larger
value of $s$.

Start with the second factorization, $R=\sigma^{\Gamma_A}
=GG^\dagger$. Moving the partial transpose to the
observables gives $z_D=\tr(RU)$ and $z_S=\tr(RV)$ with
\begin{equation}
    U=D_A\otimes D_B,\qquad V=S_A^\dagger\otimes S_B.
\end{equation}
Note that in general the operators $D_A\otimes D_B$ and $S_A\otimes S_B$ do not
commute, while the operators $U$ and $V$ commute. This is precisely why moving
the partial transpose from the state to the observables is so useful here. It
transforms the two noncommuting observables into commuting ones, allowing us to
construct their common eigenbasis and reduce the optimization problem to a
probability table.
The common orthonormal eigenvectors of $U$ and $V$ are
\begin{equation}\label{eq:PPTfifthEigenvectors}
    \ket{\psi_{rk}}=\frac1{\sqrt5}\sum_{j=0}^4
    \omega^{kj}\ket{j,r-j},\qquad r,k=0,\ldots,4,
\end{equation}
with eigenvalues $\omega^r$ and $\omega^{-k}$, respectively.

To see why we may take $R$ diagonal in this basis, replace
it by the average
\begin{equation*}
    R'=\frac1{25}\sum_{m,n=0}^4 U^mV^n R (U^mV^n)^\dagger.
\end{equation*}
This operation is called \emph{twirling}. Each of the $25$
unitaries is a product of local unitaries
\begin{equation*}
    U^mV^n=\bigl[D_A^m(S_A^\dagger)^n\bigr]
    \otimes\bigl[D_B^m S_B^n\bigr].
\end{equation*}
For any product unitary $W=A\otimes B$, we have
\begin{equation*}
    (WRW^\dagger)^{\Gamma_A}
    =(\overline A\otimes B)R^{\Gamma_A}(\overline A\otimes B)^\dagger,
\end{equation*}
where $\overline A$ is the entrywise complex conjugate of $A$.
Thus each of the $25$ states in the average is PPT, and so
is $R'$ by convexity. Since $U^mV^n$ commutes with both
$U$ and $V$, cyclicity of the trace gives
\begin{equation*}
    \tr(R'U)=\tr(RU)=z_D,\qquad
    \tr(R'V)=\tr(RV)=z_S.
\end{equation*}
By Eq.~\eqref{eq:PPTfifthEigenvectors}, $U^mV^n$ multiplies
$\ket{\psi_{rk}}$ by $\omega^{mr-nk}$. Thus averaging
multiplies the matrix element $\bra{\psi_{rk}}R\ket{\psi_{r'k'}}$
by the factor
\begin{equation*}
    \frac1{25}\sum_{m,n=0}^4\omega^{m(r-r')-n(k-k')}
    =\delta_{rr'}\delta_{kk'}.
\end{equation*}
Indeed, each of the two sums of fifth roots of unity is
five when the corresponding indices agree and zero otherwise.
The average therefore removes all off-diagonal entries
and preserves the diagonal
\begin{equation*}
\begin{gathered}
    R'=\sum_{r,k=0}^4 p_{rk}\ket{\psi_{rk}}\bra{\psi_{rk}}, \quad
    p_{rk}=\bra{\psi_{rk}}R\ket{\psi_{rk}}\geqslant0,
\end{gathered}
\end{equation*}
where $\sum_{r,k=0}^4p_{rk}=1$. Thus every feasible $\sigma$ gives a feasible
$\sigma'=(R')^{\Gamma_A}$ with the same objective value. We may therefore
restrict $R$ to this diagonal form without changing the maximum. We now drop the
prime and write $p_{rk}=\gamma_{rk}^2$ with $\gamma_{rk}\in\mathbb R$.

The table must still satisfy $\sigma=R^{\Gamma_A}\succeq0$.
In the product basis we obtain
\begin{equation*}
    \sigma_{jk,\ell m}=\frac{\delta_{j-k,\ell-m}}5
    \sum_{n=0}^4 p_{\ell+k,n}\,\omega^{n(\ell-j)}.
\end{equation*}
The difference $j-k$ labels a block. Since every difference
has a unique representation $2t$ modulo five, we can use
the basis $J_t\ket j=\ket{j+t,j-t}$ in that block. Substitution
gives the same matrix $B/5$ in all five blocks
\begin{equation}\label{eq:PPTfifthBlocks}
    \sigma=\frac15\sum_{t=0}^4 J_t B J_t^\dagger,\qquad
    B_{j\ell}=\sum_{k=0}^4 p_{j+\ell,k}\,\omega^{k(\ell-j)}.
\end{equation}
The ranges of the five isometries $J_t$ are mutually
orthogonal. Hence $\tr\sigma=\tr B$ and $\sigma\succeq0$
if and only if $B\succeq0$.

To pass between $B$ and the table $p$, define
\begin{equation*}
    (A_{rk})_{j\ell}=\delta_{j+\ell,r}\,\omega^{k(\ell-j)}.
\end{equation*}
Summing the fifth roots of unity shows that these Hermitian
matrices satisfy $\tr(A_{rk}A_{r'k'})=5\delta_{rr'}\delta_{kk'}$.
They therefore give the inverse formulas
\begin{equation}\label{eq:PPTfifthInverse}
    B=\sum_{r,k=0}^4p_{rk}A_{rk},\qquad
    p_{rk}=\tfrac15\tr(BA_{rk}).
\end{equation}
In particular, $\tr B=\sum_{r,k=0}^4p_{rk}$.

With $B,L\in\mathbb C^{5\times5}$ and all scalar unknowns real,
Eq.~\eqref{eq:PPTfifthSystem} thus reduces to $B=LL^\dagger$ and
\begin{equation}\label{eq:PPTfifthReduced}
\begin{split}
    p_{rk}&=\gamma_{rk}^2,\quad
    \sum_{r,k=0}^4p_{rk}=1,\quad p_{rk}=\tfrac15\tr(BA_{rk}),\\
    t_D^2&=\Bigl|\sum_{r,k=0}^4\omega^r p_{rk}\Bigr|^2,\qquad
    t_S^2=\Bigl|\sum_{r,k=0}^4\omega^{-k}p_{rk}\Bigr|^2.
\end{split}
\end{equation}
The two sums inside the moduli are $z_D$ and $z_S$.
Keeping $p_{rk}$ as unknowns preserves the degree bound
of two. Conversely, every solution of Eq.~\eqref{eq:PPTfifthReduced}
gives a solution of Eq.~\eqref{eq:PPTfifthSystem} with the same
$s$. Take $\sigma$ from Eq.~\eqref{eq:PPTfifthBlocks} and
denote the columns of $L$ by $\ell_n$. Then $F$ and $G$
can be chosen with columns
\begin{equation}\label{eq:PPTfifthFactors}
    f_{tn}=\tfrac1{\sqrt5}J_t\ell_n,\qquad
    g_{rk}=\gamma_{rk}\ket{\psi_{rk}}.
\end{equation}
Indeed, summing the outer products of these columns gives
$\sigma$ and $\sigma^{\Gamma_A}$, respectively.

For real $\alpha,\beta$, put $x_r=\cos(r\theta+\alpha)$ and
$y_k=\cos(k\theta-\beta)$. Applying the identity
$|z|=\max_\alpha\re(e^{i\alpha}z)$ to each moment in
Eq.~\eqref{eq:PPTfifthReduced} gives
\begin{equation}\label{eq:PPTfifthPhases}
    |z_D|+|z_S|=\max_{\alpha,\beta}
    \sum_{r,k=0}^4p_{rk}(x_r+y_k).
\end{equation}
For $\alpha=\beta=0$ the coefficient $x_r+y_k$ is largest
at the origin. To bound $p_{00}$, note that the matrix
$A_{00}$ is the parity operator $\Pi\ket j=\ket{-j}$ with
eigenvalues $\pm1$, so Eq.~\eqref{eq:PPTfifthInverse} gives
$5p_{00}=\tr(B\Pi)\leqslant\tr B=1$.

At zero phases $x_r+y_k$ is positive precisely on the two
axes and at $(\pm1,\pm1)$. To find a candidate for the
maximum, we take $p_{00}=1/5$ and look for a table supported
on these points with the same symmetries as $x_r+y_k$
\begin{equation}\label{eq:PPTfifthProb}
    (p_{rk})=\begin{pmatrix}
        1/5&b&c&c&b\\
        b&w&0&0&w\\
        c&0&0&0&0\\
        c&0&0&0&0\\
        b&w&0&0&w
    \end{pmatrix}.
\end{equation}
Since $\tr(B\Pi)=1$, the odd subspace has zero weight in
$B$. Positivity of $B$ then implies $B\Pi=B$. In particular,
$B_{1,2}=B_{1,-2}$ and $B_{1,1}=B_{1,-1}$. Using
$2\cos\theta=\varphi-1$ and $2\cos(2\theta)=-\varphi$ in
Eq.~\eqref{eq:PPTfifthBlocks}, we obtain
\begin{equation}\label{eq:PPTcoeffRelations}
    b=c+\varphi w,\qquad 2c+\varphi^2w=\tfrac15.
\end{equation}
Thus $b+c+w=1/5$, so the table is normalized and only one
parameter remains.

By Eq.~\eqref{eq:PPTcoeffRelations}, rows $j$ and $-j$ of
$B$ coincide, as do the corresponding columns. Thus it
suffices to check positivity of the principal submatrix on
the indices $0,1,2$
\begin{equation*}
    M=\begin{pmatrix}
        6c+(1+3\varphi)w&c+\sqrt5\,w&c\\
        c+\sqrt5\,w&c&c\\
        c&c&c+(2+\varphi)w
    \end{pmatrix}.
\end{equation*}
Its determinant factorizes as
\begin{equation}\label{eq:PPTfifthMinor}
    \det M=5(2+\varphi)w(c^2-w^2).
\end{equation}
Since $c,w\geqslant0$, positivity requires $w\leqslant c$.
The two moments in Eq.~\eqref{eq:PPTfifthReduced} are equal,
$z_D=z_S=5(c+\varphi w)$. Taking the nonnegative roots for
$t_D,t_S$ and using Eq.~\eqref{eq:PPTcoeffRelations} gives
\begin{equation}\label{eq:PPTfifthLinear}
    s=10(c+\varphi w)=1+5(\varphi-1)w.
\end{equation}
Since $s$ increases with $w$, we take the largest $w$
allowed by Eq.~\eqref{eq:PPTcoeffRelations} and $w\leqslant c$. Then
$b=(1+\varphi)c$ and
\begin{equation}\label{eq:PPTfifthCandidate}
    w=c=\frac{1}{5(3+\varphi)},\qquad
    s=\frac{8+2\sqrt5}{11}\equiv\lambda.
\end{equation}

Let $B_*$ be the resulting block. Dividing its column
with index $1$ by $c$ gives $u$. Subtracting $c\,uu^T$
from $B_*$ leaves $d\,vv^T$, where $d=(3-\varphi)c$ and
\begin{equation}\label{eq:PPTfifthKernel}
    \begin{aligned}
        u&=(2\varphi,1,1,1,1)^T,\\
        v&=(1,0,-\varphi,-\varphi,0)^T.
    \end{aligned}
\end{equation}
We can therefore write
\begin{equation}\label{eq:PPTcoeffBlock}
\begin{aligned}
    B_*&=c\,uu^T+d\,vv^T=L_*L_*^\dagger,\\
    L_*&=\bigl(\sqrt c\,u,\sqrt d\,v,0,0,0\bigr).
\end{aligned}
\end{equation}
Thus $B_*\succeq0$. With $\gamma_{rk}=\sqrt{p_{rk}}$ and
$t_D=t_S=\lambda/2$ we have a solution of
Eq.~\eqref{eq:PPTfifthReduced} at $s=\lambda$.

We now prove $s\leqslant\lambda$ for all feasible tables. Let $H(x,y)$ be an
arbitrary nonnegative function on the square $[-1,1]^2$. We shall choose this
function later so that the resulting upper bound on $s$ coincides with the value
$\lambda$ obtained in Eq.~\eqref{eq:PPTfifthCandidate}. For fixed phases, adding
$H(x_r,y_k)\geqslant0$ to each coefficient $x_r+y_k$ can only increase the sum
in Eq.~\eqref{eq:PPTfifthPhases}. By Eq.~\eqref{eq:PPTfifthInverse} the new sum
is $\tr(BK_{\alpha,\beta})$, where
\begin{equation}\label{eq:PPTfifthDual}
    K_{\alpha,\beta}=\frac15\sum_{r,k=0}^4
    [x_r+y_k+H(x_r,y_k)]A_{rk}.
\end{equation}
Putting $Q_{\alpha,\beta}=\lambda I-K_{\alpha,\beta}$ and
using $\tr B=1$, we obtain
\begin{equation}\label{eq:PPTfifthDeficit}
\begin{aligned}
    \lambda&-\sum_{r,k=0}^4p_{rk}(x_r+y_k) \\
    &=\tr(BQ_{\alpha,\beta})+\sum_{r,k=0}^4p_{rk}H(x_r,y_k).
\end{aligned}
\end{equation}
Since $\tr(BQ_{\alpha,\beta})=\tr(L^\dagger Q_{\alpha,\beta}L)$,
it suffices to find $H\geqslant0$ on $[-1,1]^2$ such that
$Q_{\alpha,\beta}\succeq0$ for all phases.

For $B_*$ and $\alpha=\beta=0$ the left-hand side of
Eq.~\eqref{eq:PPTfifthDeficit} vanishes, so both terms on
the right must vanish. In particular, we need $H(x_r,y_k)=0$
whenever $p_{rk}>0$. At zero phases the cosines take the
values $1$, $a=\cos\theta$ and $a'=\cos(2\theta)$. With
$\rho(x)=(a-x)/(a-a')$ we put
\begin{equation}\label{eq:PPTfifthCorrection}
    H(x,y)=(1-x)(1-y)h\bigl(\rho(x),\rho(y)\bigr),
\end{equation}
where $h$ is symmetric and $h(0,0)=0$. The first two factors
account for the axes and $h(0,0)=0$ for the four points
$(\pm1,\pm1)$. Since $\rho(a)=0$ and $\rho(a')=1$, only
$h_1=h(0,1)$ and $h_2=h(1,1)$ enter $K_{0,0}$.

The condition $\tr(B_*Q_{0,0})=0$ and
Eq.~\eqref{eq:PPTcoeffBlock} give
\begin{equation*}
    c\,u^TQ_{0,0}u+d\,v^TQ_{0,0}v=0.
\end{equation*}
For $Q_{0,0}\succeq0$ this implies $Q_{0,0}u=Q_{0,0}v=0$.
The two components $(Q_{0,0}u)_1=0$ and $(Q_{0,0}v)_0=0$
give, respectively
\begin{equation*}
    2h_1-h_2=\frac{1+3\sqrt5}{11},\qquad
    h_1-h_2=\frac{9\sqrt5-19}{11}.
\end{equation*}
Thus $h_1=(20-6\sqrt5)/11$ and $h_2=(39-15\sqrt5)/11$.
One choice of $h$ with these values is
\begin{equation}\label{eq:PPTfifthH}
\begin{aligned}
    h(\xi,\eta)&=h_1[f(\xi)+f(\eta)]-(2h_1-h_2)g(\xi\eta),\\
    f(w)&=\tfrac13w^2(2+w),\quad g(w)=\tfrac15w^2(9-4w).
\end{aligned}
\end{equation}
To verify positivity, put $X=\sin^2(5\alpha/2)$ and $Y=\sin^2(5\beta/2)$. We
first prove the bound
\begin{equation}\label{eq:PPTfifthDet}
    \det Q_{\alpha,\beta}\geqslant\frac{X^2+Y^2}{50000}.
\end{equation}
The determinant is a polynomial of degree at most four in
each of $X,Y$. Indeed, writing $D,S$ for the local clock
and shift, we have
\begin{equation*}
\begin{aligned}
    S A_{rk} S^\dagger&=A_{r-2,k},&
    D A_{rk} D^\dagger&=A_{r,k-1},\\
    \overline{A_{rk}}&=A_{r,-k},&
    \Pi A_{rk}\Pi&=A_{-r,-k}.
\end{aligned}
\end{equation*}
Since $2$ is invertible modulo five, the first two identities
give period $\theta$ in both phases. Complex conjugation
reverses $\beta$ and parity reverses both phases, so the
determinant is even in each phase. By
Eqs.~\eqref{eq:PPTfifthCorrection} and~\eqref{eq:PPTfifthH},
the trigonometric degree in either phase is at most four for
each matrix entry and $20$ for the determinant. Thus only
products of $\cos(5j\alpha)$ and $\cos(5k\beta)$ with
$0\leqslant j,k\leqslant4$ occur. Now $\cos(5\alpha)=1-2X$
and $\cos(5\beta)=1-2Y$, which proves the assertion.

We can verify Eq.~\eqref{eq:PPTfifthDet} and $H\geqslant0$
in the same way. Put $e_i(X)=X^i(1-X)^{4-i}$ and expand
\begin{equation}\label{eq:PPTfifthBasis}
    P(X,Y)=\sum_{i,j=0}^4 b_{ij}e_i(X)e_j(Y).
\end{equation}
For $P=\det Q_{\alpha,\beta}-(X^2+Y^2)/50000$ we find
$b_{00}=b_{10}=b_{01}=0$ and all other coefficients exceed
$8\times10^{-7}$. For $P=h(\mu X,\nu Y)$ with
$\mu,\nu\in\{\rho(-1),\rho(1)\}$, the coefficients with
$i,j\leqslant1$ vanish and all others exceed $1/20$.
The four choices of $\mu,\nu$ cover the range of
$(\rho(x),\rho(y))$ for $x,y\in[-1,1]$. Since $e_i$ is
nonnegative on $[0,1]$, both inequalities follow.

To check the coefficient bounds by exact interpolation, put
\begin{equation*}
    d_r(z)=\frac{\omega^rz+\omega^{-r}z^{-1}}2,\qquad
    T(z)=\frac{2-z^5-z^{-5}}4.
\end{equation*}
For $z=e^{i\alpha}$ and $z'=e^{-i\beta}$ we have
$x_r=d_r(z)$, $y_k=d_k(z')$ and $(X,Y)=(T(z),T(z'))$.
This substitution in Eq.~\eqref{eq:PPTfifthDual} gives the
determinant at $(T(z),T(z'))$ for all nonzero $z,z'$,
since the two Laurent polynomials agree on the unit circles.

Take $(z_0,\ldots,z_4)=(1,-1,2,-2,3)$ and $X_i=T(z_i)$.
With $E_{ij}=e_j(X_i)$ and $W_{ij}=P(X_i,X_j)$,
Eq.~\eqref{eq:PPTfifthBasis} gives
\begin{equation*}
    (b_{ij})=E^{-1}W(E^{-1})^T.
\end{equation*}
The nodes are distinct, so $E$ is invertible. All operations
are in $\mathbb Q(\omega)$ and the coefficients belong to
$\mathbb Q(\sqrt5)$, where signs can be checked exactly.

By Eq.~\eqref{eq:PPTfifthDet}, $Q_{\alpha,\beta}$ is
nonsingular outside the lattice $\theta\mathbb Z^2$. The
complement of this lattice is path connected. Since the
eigenvalues of the Hermitian matrix $Q_{\alpha,\beta}$
vary continuously, none can change sign there. It thus
suffices to check positive definiteness at a single point.
For the leading principal minors of $Q_{\pi,0}$, Eq.~\eqref{eq:PPTfifthDual} gives
\begin{equation*}
\begin{gathered}
    \Delta_1>0.7,\qquad\Delta_2>0.17,\qquad\Delta_3>0.006,\\
    \Delta_4>0.004,\qquad\Delta_5>0.00003.
\end{gathered}
\end{equation*}
By Sylvester's criterion $Q_{\pi,0}$ is positive definite.
The same holds throughout the complement of the lattice,
and by continuity $Q_{\alpha,\beta}\succeq0$ everywhere.

Equations~\eqref{eq:PPTfifthPhases} and~\eqref{eq:PPTfifthDeficit}
now give $s\leqslant |z_D|+|z_S|\leqslant\lambda$ for every
feasible table. Since the solution in
Eq.~\eqref{eq:PPTfifthCandidate} attains this bound, we obtain
\begin{equation}\label{eq:PPTfifth}
    \mathcal P(\theta,\theta)=\frac{8+2\sqrt5}{11}
    \simeq1.13383054.
\end{equation}
This is the larger root of $11s^2-16s+4=0$.

We can now compute the maximizing state. For each $t$,
Eq.~\eqref{eq:PPTfifthFactors} gives two nonzero columns of $F$
\begin{equation*}
    f_{t0}=\sqrt{c/5}\,J_tu,\qquad
    f_{t1}=\sqrt{d/5}\,J_tv.
\end{equation*}
The other fifteen columns vanish. Normalizing $f_{t0}$ and
$f_{t1}$ as in
Eq.~\eqref{eq:PPTcoeffEnsemble} gives $\ket{u_t}$ and
$\ket{v_t}$, respectively. For example, we have
\begin{equation}\label{eq:PPTcoeffKets}
\begin{aligned}
    \ket{u_0}&=\frac{2\varphi\ket{0,0}+\sum_{j=1}^4\ket{j,j}}
                         {\sqrt{8+4\varphi}},\\
    \ket{v_0}&=\frac{\ket{0,0}-\varphi(\ket{2,2}+\ket{3,3})}
                         {\sqrt{3+2\varphi}}.
\end{aligned}
\end{equation}
For general $t$ replace $\ket{j,j}$ by $\ket{j+t,j-t}$.
Since $u^Tv=0$, the ten kets are orthonormal. Their weights are
\begin{equation*}
    w_u=\|f_{t0}\|^2=\frac{30+2\sqrt5}{275},\quad
    w_v=\|f_{t1}\|^2=\frac{25-2\sqrt5}{275}.
\end{equation*}
Since $5(w_u+w_v)=1$, a maximizing density matrix is
\begin{equation}\label{eq:PPTcoeffState}
    \sigma_*=\sum_{t=0}^4\bigl(
    w_u\ket{u_t}\bra{u_t}+w_v\ket{v_t}\bra{v_t}\bigr).
\end{equation}
This state has rank ten. Together with the factors above and
$t_D=t_S=\lambda/2$, it solves Eq.~\eqref{eq:PPTfifthSystem} at $s=\lambda$. For
the ideal GKP mixture, keep the same weights and replace $|j\rangle_X$ by the
corresponding GKP state given by Eq.~\eqref{eq:PPTGKPmap}.

\subsection{Wigner-positive states}\label{sec:Wigner}

For an $n$-mode state $\rho$, we denote its Wigner function
by $w_\rho$ and use the Fourier convention
\begin{equation*}
    \tr(\rho W_u)=\int_{\mathbb R^{2n}}e^{iu\cdot z}w_\rho(z)\,d^{2n}z,
\end{equation*}
with the Fourier transform understood in $L^2$ if necessary.
Let $\mathrm{W}_+$ be the set of all $n$-mode states $\rho$ with
$w_\rho(z)\geqslant0$ for every $z$. The diagonal of $\mathcal P$ gives the
tight bound for these states, just as the diagonal of $\mathcal S$ gives the
beam-splitter bound in Eq.~\eqref{eq:B}.

\begin{thrm}\label{thrm:W}
For any $\xi,\zeta\in\mathbb R^{2n}$ with
$\theta=\xi^{\mathsf T}J\zeta$, the supremum over Wigner-positive states is
\begin{equation}\label{eq:W}
    \mathcal W(\theta)\equiv\sup_{\rho\in\mathrm{W}_+}C_\rho(\xi,\zeta)
    =\mathcal P(\theta/2,\theta/2).
\end{equation}
Thus $C_\rho(\xi,\zeta)>\mathcal W(\theta)$ certifies that the Wigner
function of $\rho$ takes negative values.
\end{thrm}
Since $\mathcal P$ is $2\pi$-periodic in each argument,
we have $\mathcal W(\theta+4\pi)=\mathcal W(\theta)$.
In particular, Eqs.~\eqref{eq:PPTpi} and~\eqref{eq:PPTspecial} give
\begin{equation*}
    \mathcal W(0)=2,\qquad \mathcal W(2\pi)=1,\qquad
    \mathcal W(4\pi)=2.
\end{equation*}
It seems counterintuitive that a shift of $2\pi$ matter, because it leaves the
phase $e^{-i\theta}$ in the Weyl commutation relation unchanged. For a
Wigner-positive state, $w_\rho$ is a probability density on phase space. With
respect to this density, the random variables $X=e^{i\xi\cdot z}$ and
$Y=e^{i\zeta\cdot z}$ have the same averages $u=\langle W_\xi\rangle$ and
$v=\langle W_\zeta\rangle$ as the corresponding Weyl operators. The averages of
their products differ by a phase
\begin{equation}
    \mathbb E_{w_\rho}[XY]=\langle W_{\xi+\zeta}\rangle, \quad
    \langle W_\xi W_\zeta\rangle
    =e^{-i\theta/2}\langle W_{\xi+\zeta}\rangle.
\end{equation}
At $\theta=2\pi$ the Weyl operators commute, yet the two product
averages are negatives of each other.

The two product averages obey the same bound for different reasons.
For the classical average, $w_\rho\geqslant0$ allows us to apply
the Cauchy--Schwarz inequality to the centered random variables.
Writing $\mathbb E=\mathbb E_{w_\rho}$, we obtain
\begin{equation*}
    \begin{aligned}
        |\mathbb E[X&Y]-uv|^2
        =|\mathbb E[(X-u)(Y-v)]|^2\\
        &\leqslant\mathbb E[|X-u|^2]\,\mathbb E[|Y-v|^2]
        =(1-|u|^2)(1-|v|^2),
    \end{aligned}
\end{equation*}
since $|X|=|Y|=1$. If $w_\rho$ takes negative values, even the
integral of a squared modulus against $w_\rho$ can be negative,
so the inequality can fail.

For the quantum average, positivity of the density operator
$\rho\succeq0$ suffices. Put $A=W_\xi-uI$ and $B=W_\zeta-vI$.
Applying the Cauchy--Schwarz inequality to $A^\dagger$ and $B$
with respect to the positive semidefinite form
$(F,G)_\rho=\tr(\rho F^\dagger G)$ gives
\begin{equation*}
    \begin{aligned}
        |\langle W_\xi W_\zeta\rangle&-uv|^2
        =|\langle AB\rangle|^2\\
        &\leqslant\langle AA^\dagger\rangle
        \langle B^\dagger B\rangle
        =(1-|u|^2)(1-|v|^2),
    \end{aligned}
\end{equation*}
where the last equality follows from the unitarity of the Weyl
operators. This estimate holds for every physical state.

If $\mathcal W(\theta)=2$, there is a sequence of Wigner-positive
states for which both $|u|$ and $|v|$ tend to one. The two product
averages must then approach each other while their moduli tend to
one. This requires $e^{-i\theta/2}=1$, i.e., $\theta\in4\pi\mathbb Z$.
Since $\mathcal W(0)=2$, the fundamental period is $4\pi$.

At $\theta=2\pi$ we can see explicitly how the classical estimate
fails for states approaching the unrestricted bound
$\mathcal M(2\pi)=2$. Along any such sequence, the quantum estimate
gives $\langle W_\xi W_\zeta\rangle-uv\to0$. Since
$\langle W_{\xi+\zeta}\rangle=-\langle W_\xi W_\zeta\rangle$,
we have $|\langle W_{\xi+\zeta}\rangle-uv|\to2$, whereas the
classical estimate would force this quantity to tend to zero.

For one mode, the gap between the PPT and separability bounds at
$\theta_A=\theta_B=2\pi/5$ gives
\begin{equation*}
    \mathcal B(4\pi/5)\simeq1.09998
    <\mathcal W(4\pi/5)=\frac{8+2\sqrt5}{11}.
\end{equation*}
Thus two values of the characteristic function can certify that a
Wigner-positive state lies outside the convex hull of beam-splitter
states.

\section{Example of non-detection}

In the section on separability we have already seen examples of NPT states not
detected by our condition, orange region outside the blue one in
Fig.~\ref{fig:example}. The regions of violation are computed numerically and we
present no certificate that there is no violation outside those regions. Here we
construct an NPT state which provably does not violate our condition. 

Define a single-mode Gaussian random-displacement channel
\begin{equation}
 \mathcal{D}(\rho)=\frac2\pi\int_{\mathbb{C}}e^{-2|\alpha|^2}
                  D(\alpha)\rho D^\dagger(\alpha)\,d^2\alpha.
\end{equation}
This channel is completely positive and trace preserving since
$(2/\pi)e^{-2|\alpha|^2}d^2\alpha$ is a probability measure. Consider the state
\begin{equation*}
 \rho_{\rm nd}=(\mathcal{D}\otimes\mathcal{D})
                 (|\psi_-\rangle\langle\psi_-|),\quad
 |\psi_-\rangle=\frac{1}{\sqrt{2}}(|1,0\rangle-|0,1\rangle).
\end{equation*}
This state is NPT and thus entangled. An NPT certificate is the
vector
\begin{equation}
    |v\rangle=\frac{1}{\sqrt{14}}(|0,0\rangle+2|1,1\rangle+3|2,2\rangle).
\end{equation}
For this state we have
\begin{equation}
    \langle v|\rho_{\rm nd}^{\mathsf{T}_2}|v\rangle=-\frac4{1701}<0.
\end{equation}
On the other hand, this state has the following property:
\begin{equation*}
    C_{\rho_{\rm nd}}(\xi, \zeta) \leqslant
    C_{|00\rangle\langle00|}(\xi, \zeta) \leqslant 
    \mathcal{S}(\theta_1, \theta_2) \leqslant 
    \mathcal{P}(\theta_1, \theta_2),
\end{equation*}
where $\xi = (a_1, b_1, a_2, b_2)$, $\zeta = (c_1, d_1, c_2, d_2)$ and $\theta_1
= a_1 d_1 - b_1 c_1$, $\theta_2 = a_2 d_2 - b_2 c_2$. It follows that $\rho_{\rm
nd}$ satisfies the separability condition for all $\xi$ and $\zeta$, though it
is NPT and thus entangled.

\section{Summary}

We have obtained four tight bounds on $C_\rho(\xi,\zeta)$, the sum of the
moduli of two values of the characteristic function. For any number of modes,
the Gaussian and physicality bounds depend only on the symplectic product
$\theta=\xi^{\mathsf T}J\zeta$. The separability and PPT bounds depend on the
two local contributions $\theta_A$ and $\theta_B$ to $\theta$. When both are
rational multiples of $2\pi$, finite systems of polynomial equations determine
these bounds and the coefficients of the corresponding ideal GKP states.

Even for fixed local products, the choice of $\xi$ and $\zeta$ can determine
whether a given state exceeds the separability bound. Our numerical results
for the lossless GKP Bell states of Eq.~\eqref{eq:Psi-pm} indicate that we
can detect arbitrarily weak entanglement as $\ket{\Psi_{+,\kappa}}$ approaches
the two-mode vacuum. For $\ket{\Psi_{-,\kappa}}$ we find violations only up
to $\kappa_*\simeq0.51574$. 

We have also constructed an NPT state $\rho_{\rm nd}$ for which the modulus of
the characteristic function nowhere exceeds that of the two-mode vacuum. Its
entanglement therefore escapes detection by Eq.~\eqref{eq:ent-cond} for every
pair $\xi,\zeta$.

The same condition can nevertheless detect bound entanglement. At
$\theta_A=\theta_B=\pi$ we have $\mathcal S=\mathcal P=1$, so any violation
of the separability bound certifies a negative partial transpose. At
$\theta_A=\theta_B=2\pi/5$ the PPT bound exceeds the separability bound by
approximately $0.03385$. Physical PPT states approximating the ideal GKP
mixture constructed from Eq.~\eqref{eq:PPTcoeffState} can thus exceed
$\mathcal S$. Two values of the characteristic function then suffice to
certify their entanglement.

\begin{acknowledgments}
The authors thank the BMFTR (via QR.N, QuaPhySI, and QuKuK) and the EU (via
CLUSTEC) for their support.
\end{acknowledgments}

\section*{AI Use Disclosure}

We used ChatGPT and Codex (OpenAI, GPT-6) to help develop and simplify proofs,
search the literature  and write code for numerical calculations and figures. We
also used these tools to write formal proofs of
Theorems~\ref{thrm:M}--\ref{thrm:S} and \ref{thrm:PPT}--\ref{thrm:W} using
Mathlib (Theorem~\ref{thrm:B} is proved in the text). Lean~4 verified these
proofs. We take full responsibility for the content of this paper.

\appendix

\section{Proof of Theorem~\ref{thrm:G}}

Displacements affect only the phases of the Weyl averages, so we
may assume zero first moments. Write $X=\xi\cdot r$, $Y=\zeta\cdot r$
and let $u,v$ be their variances and $w$ their symmetrized covariance.
The Gaussian characteristic function gives
\begin{equation}\label{eq:Gvariances}
    C_\rho(\xi,\zeta)=e^{-u/2}+e^{-v/2}.
\end{equation}
Since $[X,Y]=i\theta$, Cauchy--Schwarz inequality produces the following
relation:
\begin{equation}\label{eq:Guncertainty}
    uv\geqslant|\langle XY\rangle|^2=w^2+\theta^2/4.
\end{equation}
If $\theta=0$, the span of $\xi,\zeta$ is isotropic, so we can
choose canonical coordinates in which $X,Y$ involve only positions.
Squeezing these positions in the vacuum sends both variances to
zero. This gives the supremum $2$, attained only for $\xi=\zeta=0$,
when every state is optimal. Indeed, any nonzero quadrature has
positive variance by Eq.~\eqref{eq:Guncertainty} applied to it and
a conjugate quadrature.

For $\theta\ne0$, put $\lambda=|\theta|/4$ and $t=\tfrac12\log(u/v)$.
Substituting $u=\sqrt{uv}\,e^t$ and $v=\sqrt{uv}\,e^{-t}$ into
Eq.~\eqref{eq:Gvariances} and using $\sqrt{uv}\geqslant|\theta|/2$
we obtain
\begin{equation}\label{eq:Gscalar}
    C_\rho(\xi,\zeta)\leqslant f(t)
    \equiv e^{-\lambda e^t}+e^{-\lambda e^{-t}}.
\end{equation}
Equality holds exactly when $uv=\theta^2/4$, which forces $w=0$. A pure Gaussian
state realizes equality for every $t$. Indeed, the operators
\begin{equation*}
    Q=X/\sqrt{|\theta|},\qquad
    P=\mathrm{sgn}(\theta)Y/\sqrt{|\theta|}
\end{equation*}
form a canonical pair. Complete it to a symplectic basis and take
a squeezed vacuum with covariance $\tfrac12\diag(e^t,e^{-t})$
on this mode and the vacuum on the others.

The function $f$ is even, with derivative
\begin{equation*}
    f'(t)=2\lambda e^{-\lambda\cosh t}\sinh(\lambda\sinh t-t).
\end{equation*}
For $t>0$ the sign of $f'(t)$ is that of $\lambda\sinh(t)/t-1$, which
increases strictly since $\sinh(t)/t=\int_0^1\cosh(st)\,ds$.
Thus every stationary point with $t>0$ is a minimum. The supremum
is the larger of $f(0)=2e^{-\lambda}$ and $\lim_{t\to\infty}f(t)=1$.
The only possible finite maximizer is $t=0$, which is optimal
precisely for $\lambda\leqslant\log2$. This gives the stated
conditions $u=v=|\theta|/2$ and $w=0$. For $\lambda>\log2$ the
squeezed vacua approach the bound as $t\to\infty$.

For $n=1$ and $0<|\theta|\leqslant4\log2$ the centered optimizer
satisfies $\langle Q^2+P^2\rangle=1$. Its mean photon number in this mode
vanishes, so it is the vacuum of $(Q,P)$. For $\xi=(a,b)$ and
$\zeta=(c,d)$ the condition $(Q+iP)\psi_*=0$ reads
\begin{equation*}
    \psi_*'(x)=-\frac{|\theta|+i(ab+cd)}{b^2+d^2}\,x\psi_*(x),
\end{equation*}
whose normalized solution is given after Theorem~\ref{thrm:G}.

\section{Proof of Theorem~\ref{thrm:M}}

We first show that the supremum depends only on the commutation
phase of the two unitaries. To include the support function in
Eq.~\eqref{eq:Sharper}, take arbitrary weights
$\lambda,\mu\geqslant0$ and write
\begin{equation*}
    h(U,V)=\sup_\rho\bigl(\lambda|\langle U\rangle_\rho|
                      +\mu|\langle V\rangle_\rho|\bigr).
\end{equation*}
If $R,T$ are commuting unitaries on an auxiliary system, then
\begin{equation}\label{eq:Maux}
    h(U\otimes R,V\otimes T)=h(U,V).
\end{equation}
For a joint eigenstate of $R,T$ the extra factors contribute
only phases. The same idea works for continuous spectra. Partition
each unit circle into finitely many arcs of diameter at most
$\epsilon$ and measure the corresponding joint spectral projections
on the auxiliary system. For an arbitrary joint input state, let
$p_j$ and $\rho_j$ be the outcome probabilities and the conditional
states of the original system. Replacing $R$ on each joint
subspace by a phase $r_j$ from its arc changes it by at most
$\epsilon$ in operator norm. Thus
\begin{equation*}
    |\langle U\otimes R\rangle|
    \leqslant\Big|\sum_j p_j r_j\langle U\rangle_{\rho_j}\Big|
                 +\epsilon
    \leqslant\sum_j p_j|\langle U\rangle_{\rho_j}|+\epsilon.
\end{equation*}
The same estimate holds for $V\otimes T$ with the same ensemble.
Adding with weights and letting $\epsilon\to0$ gives the upper
bound. Conversely, append a unit vector in any nonzero joint
subspace. Both auxiliary averages then have modulus at least
$1-\epsilon$, proving the reverse bound.

Now suppose $UV=e^{-i\theta}VU$ and $U'V'=e^{-i\theta}V'U'$.
Consider the pair
\begin{equation}\label{eq:Mtransfer}
    U\otimes\overline{U'}\otimes U',\qquad
    V\otimes\overline{V'}\otimes V',
\end{equation}
where the bar denotes complex conjugation in a fixed basis.
The commutation phases cancel on the last two factors.
Dropping these factors by Eq.~\eqref{eq:Maux} gives $h(U,V)$.
The phases also cancel on the first two factors, so dropping
those instead gives $h(U',V')$. Hence
\begin{equation}\label{eq:Mrep}
    h(U,V)=h(U',V')\equiv h_\theta(\lambda,\mu).
\end{equation}
On $\ell^2(\mathbb Z)$ take $D\ket k=e^{ik\theta}\ket k$ and
$S\ket k=\ket{k-1}$. These unitaries obey $DS=e^{-i\theta}SD$.
We claim that
\begin{equation}\label{eq:M2chain}
    h_\theta(\lambda,\mu)
    =\sup_{\|c\|=1}\bigl(\lambda\re\langle c,Dc\rangle+
                         \mu\re\langle c,Sc\rangle\bigr).
\end{equation}
By convexity and the spectral decomposition of a density operator,
it suffices to consider unit vectors. Starting with
any $c$, replace $c_k$ by $|c_k|$. This preserves the $D$ average
and makes the $S$ average $\sum_k|c_k||c_{k+1}|$, at least the
modulus of its original value.

To do the same for $D$, take the Fourier series
$f(t)=\sum_k |c_k|e^{ikt}$ with measure $dt/(2\pi)$ on the circle.
Here $S$ multiplies by $e^{-it}$ and $D$ translates $t$ by $\theta$.
Replacing $f$ by $|f|$ preserves the $S$ average, while
\begin{equation}\label{eq:Mphase}
    \left|\int\overline{f(t)}f(t+\theta)\,\frac{dt}{2\pi}\right|
    \leqslant\int |f(t)|\,|f(t+\theta)|\,\frac{dt}{2\pi}.
\end{equation}
Since $|f|$ is even, its Fourier coefficients are real. By
Parseval's identity they form a unit vector, and the two averages
on this vector are at least the original moduli. This proves
Eq.~\eqref{eq:M2chain}.

For $\lambda=\mu=1$ the operator $D+D^\dagger+S+S^\dagger$ is
$H_{\theta/(2\pi),0}$. By Eq.~\eqref{eq:M2chain} the supremum
of its Rayleigh quotients is $2h_\theta(1,1)$. The triangle
inequality bounds their absolute values by the same number.
Self-adjointness therefore gives
\begin{equation}\label{eq:Mvariational}
    E(\theta/(2\pi))=2h_\theta(1,1)=2\mathcal M(\theta).
\end{equation}
For $\theta\ne0$ we may replace $\zeta$ by $-\zeta$ to take
$\theta>0$. Put $a=\sqrt\theta$. As in the Gaussian proof,
$Q=\xi\cdot r/a$ and $P=\zeta\cdot r/a$ are the quadratures
of one mode. To approximate the two averages of a unit lattice
vector $c$, take a smooth normalized packet $b_\delta$ supported
in $(0,\delta)$
with $\delta<a$ and set
\begin{equation}\label{eq:Mpackets}
    \psi_\delta(x)=\sum_k c_k b_\delta(x-ka).
\end{equation}
The packets have disjoint supports, so $\|\psi_\delta\|=\|c\|=1$.
Translation by $a$ gives $\langle e^{iaP}\rangle=\langle c,Sc\rangle$
exactly, while
\begin{equation*}
    \langle e^{iaQ}\rangle
    =\langle c,Dc\rangle\int_0^\delta e^{iax}|b_\delta(x)|^2\,dx
    \xrightarrow[\delta\to0]{}\langle c,Dc\rangle.
\end{equation*}
Finite trains suffice by density of finitely supported sequences.

Both averages depend only on the reduced state of this mode,
and a displacement shifts $Q$ and $P$ independently. We can
therefore make both averages real and nonnegative. Attainment
would then give a state maximizing the expectation of
\begin{equation*}
    A=2\cos(aQ)+2\cos(aP).
\end{equation*}
Writing $b=\sup\mathrm{spec}(A)$, a maximizing state would have
zero expectation of $bI-A\succeq0$, so its support would lie
in the $b$-eigenspace.

In fact $A$ has no eigenvalues. In position space
\begin{equation*}
    (A\psi)(x)=\psi(x-a)+\psi(x+a)+2\cos(ax)\psi(x).
\end{equation*}
If $A\psi=E\psi$, write $c_k(s)=\psi(s+ka)$ for $0\leqslant s<a$.
Putting $\alpha=\theta/(2\pi)$ gives
\begin{equation}\label{eq:Mlattices}
    H_{\alpha,as}c(s)=Ec(s),\quad
    \int_0^a\|c(s)\|^2\,ds=\|\psi\|^2.
\end{equation}
In particular $c(s)$ is square summable for almost every $s$.

For fixed $E$ let $P_\phi$ project onto the $E$-eigenspace of
$H_{\alpha,\phi}$. Its rank is at most two, since two consecutive
entries determine a solution of the recurrence \eqref{eq:harper}.
Since $S H_{\alpha,\phi} S^\dagger=H_{\alpha,\phi+\theta}$,
the phase average
\begin{equation*}
    \int_0^{2\pi}\bra k P_\phi\ket k\,\frac{d\phi}{2\pi}
\end{equation*}
is the same for every $k$. The integrand is measurable, since
$P_\phi$ is the strong limit of $e^{-n(H_{\alpha,\phi}-EI)^2}$
as $n\to\infty$. Summing the averages over $k$ gives the mean
rank, at most two. Infinitely many equal nonnegative terms can
have a finite sum only if each vanishes. Hence $P_\phi=0$ for
almost every $\phi$, and
Eq.~\eqref{eq:Mlattices} forces $\psi=0$.

Finally, when $\theta=0$ the two Weyl operators commute and
Eq.~\eqref{eq:Maux} with $U=V=1$ gives $\mathcal M(0)=2$.
For any nonzero $\eta$, the operator $W_\eta$ is multiplication
by $e^{ix}$ in suitable canonical coordinates. It has no
eigenvectors, since each level set has measure zero. Its average
therefore cannot have modulus one, by the equality condition
in Cauchy--Schwarz applied to each pure component. The supremum
is attained only for $\xi=\zeta=0$.

\section{Proof of Theorem~\ref{thrm:Mrational}}

For $\theta=2\pi p/q$ the clock and shift matrices $D_\theta,S$
of Theorem~\ref{thrm:Mrational} satisfy
$D_\theta S=e^{-i\theta}S D_\theta$, including $q=1,2$.
By Eq.~\eqref{eq:Mrep} we may use this finite pair to compute
$h_\theta(\lambda,\mu)$. As in the proof of Eq.~\eqref{eq:M2chain},
take absolute values first in the site basis and then in the
Fourier basis. The same proof applies to the ring because the
discrete Fourier transform uses the $q$ points $t=2\pi j/q$
with uniform weight $1/q$, and translation by $\theta$ permutes
them.

In particular, for every complex unit vector $c$ there is a
real unit vector $d$ such that
\begin{equation}\label{eq:Mring}
    \re\langle d,D_\theta d\rangle\geqslant
        |\langle c,D_\theta c\rangle|,\quad
    \re\langle d,Sd\rangle\geqslant|\langle c,Sc\rangle|.
\end{equation}
We may also take $d$ entrywise nonnegative by one last replacement
$d_j\mapsto|d_j|$. Maximizing the weighted sum of the real parts
is now a Rayleigh quotient problem for the matrix in
Theorem~\ref{thrm:M2}. We obtain
\begin{equation}\label{eq:MrationalVar}
    h_\theta(\lambda,\mu)
    =\lambda_{\mathrm{max}}\bigl(H_\theta(\lambda,\mu)\bigr).
\end{equation}
At $\lambda=\mu=1$ this proves the formula for $\mathcal M$.

For $\mu>0$ the matrix $H_\theta(\lambda,\mu)+\lambda I$ is
nonnegative and irreducible, since the shift connects the entire
ring. The Perron--Frobenius theorem gives a simple largest
eigenvalue and a strictly positive eigenvector. For $\mu=0$ and
$\lambda>0$, only the diagonal entry at $j=0$ equals $\lambda$,
since $p,q$ are coprime. This also proves simplicity for all
weights in Theorem~\ref{thrm:M2}.

\section{Proof of Theorem~\ref{thrm:M2}}

For $x,y\geqslant0$, the largest projection of $(x,y)$ onto a
unit vector in the first quadrant is its length. Applying this
to the two Weyl moduli and taking the suprema over states and
directions in either order gives, for every $\theta$
\begin{equation}\label{eq:M2support}
    \sqrt{\mathcal M_2(\theta)}
    =\max_{0\leqslant\phi\leqslant\pi/2}
      h_\theta(\cos\phi,\sin\phi).
\end{equation}
The maximum exists because each modulus is at most one, so
changing the weights by $\Delta\lambda,\Delta\mu$ changes the
support function by at most $|\Delta\lambda|+|\Delta\mu|$.
For rational $\theta/(2\pi)$, substituting
Eq.~\eqref{eq:MrationalVar} and squaring gives Eq.~\eqref{eq:M2}.
Simplicity was proved above, including both endpoints.

\section{Proof of Theorem~\ref{thrm:M2plateau}}

The operator bound we need follows from a norm estimate for the
almost Mathieu operator due to Boca and Zaharescu~\cite{BocaZaharescu2005}.
We give a direct proof from the Weyl commutation relation that
shows how the threshold $\theta=\pi/2$ arises.

Fix a state $\rho$ and multiply $W_\xi$ and $W_\zeta$ by phase
factors so that the resulting unitaries $U_1$ and $U_2$ have
nonnegative averages $x_\rho=|\langle W_\xi\rangle|$ and
$y_\rho=|\langle W_\zeta\rangle|$, respectively. The commutation
relation $U_1U_2=e^{-i\theta}U_2U_1$ is unchanged. Write
$U_j=C_j+iS_j$ in terms of the two Hermitian operators
\begin{equation*}
    C_j=\frac{U_j+U_j^\dagger}{2},\qquad
    S_j=\frac{U_j-U_j^\dagger}{2i}.
\end{equation*}
Then $C_j^2+S_j^2=I$, $\langle C_1\rangle=x_\rho$ and
$\langle C_2\rangle=y_\rho$.

For $0<\theta\leqslant\pi$ put $\tau=\cot(\theta/2)$.
For $r,s\in\{-1,1\}$ we have
$U_2^sU_1^r=e^{irs\theta}U_1^rU_2^s$, so
\begin{equation*}
    U_1^rU_2^s+U_2^sU_1^r=irs\,\tau[U_1^r,U_2^s].
\end{equation*}
Summing over the four choices of signs gives
\begin{equation*}
    C_1C_2+C_2C_1=-i\tau[S_1,S_2].
\end{equation*}
To bound a projection $\lambda x_\rho+\mu y_\rho$, we square the
corresponding observable. For real $\lambda,\mu$ with
$\lambda^2+\mu^2=1$, set
\begin{equation*}
    A=\lambda C_1+\mu C_2,\qquad B=\lambda S_1+i\mu S_2.
\end{equation*}
Using the commutator identity for the cross term in $A^2$ gives
\begin{equation}\label{eq:M2squares}
    \begin{aligned}
        I-A^2&=\lambda^2 S_1^2+\mu^2 S_2^2
        +i\tau\lambda\mu[S_1,S_2]\\
        &=(1-\tau)(\lambda^2 S_1^2+\mu^2 S_2^2)
        +\tau B^\dagger B.
    \end{aligned}
\end{equation}
For $\pi/2\leqslant\theta\leqslant\pi$ we have $0\leqslant\tau\leqslant1$,
so both terms on the last line are positive semidefinite. Hence
\begin{equation*}
    (\lambda x_\rho+\mu y_\rho)^2
    =\langle A\rangle^2\leqslant\langle A^2\rangle\leqslant1.
\end{equation*}
Maximizing over the direction $(\lambda,\mu)$ gives
$x_\rho^2+y_\rho^2\leqslant1$ for every state.

By Eqs.~\eqref{eq:Mrep} and~\eqref{eq:M2support} we may use the
lattice pair $D,S$ on $\ell^2(\mathbb Z)$. A single site
gives $(1,0)$ and hence $\mathcal M_2(\theta)\geqslant1$.
To see when this can be improved, add equal amplitudes at
the two neighboring sites. For $t\geqslant0$ take
\begin{equation*}
    \ket c=\frac{\ket0+t(\ket{-1}+\ket1)}{\sqrt{1+2t^2}}.
\end{equation*}
The averages of $D$ and $S$ are $(1+2t^2\cos\theta)/(1+2t^2)$
and $2t/(1+2t^2)$, respectively. Their squared moduli give
\begin{equation}\label{eq:M2three}
    \mathcal M_2(\theta)\geqslant
    1+\frac{4t^2(\cos\theta-t^2\sin^2\theta)}{(1+2t^2)^2}.
\end{equation}
For $0\leqslant\theta<\pi/2$ the correction is positive for
all sufficiently small $t>0$. This proves both claims.

\section{Proof of Theorem~\ref{thrm:S}}

Every separable state is a trace-norm limit of finite mixtures of
product states. Since $C_\rho$ is convex and
$|C_\rho-C_\sigma|\leqslant2\|\rho-\sigma\|_1$, it suffices to
consider product states. For these states $C_\rho=x_Ax_B+y_Ay_B$.

Fixing the state on $B$ gives the supremum
$h_{\theta_A}(x_B,y_B)$ on $A$. By Eq.~\eqref{eq:Mrep} we can therefore
replace the Weyl pair on $A$ by any pair with the same commutation
phase. The same holds on $B$. This proves dependence
only on the two phases and hence periodicity. Choosing the
one-mode representatives and taking closures gives
Eq.~\eqref{eq:Sgeom}, since the sets $\mathcal K_{\theta_X}$ are
compact. For $\theta_X=0$ we can use the scalar pair $(1,1)$.

To change a local product by $\Delta_X=\theta'_X-\theta_X$,
append one vacuum mode on side $X$ and extend $\xi_X,\zeta_X$
by $(r_X,0)$ and $(0,\mathrm{sgn}(\Delta_X)r_X)$, respectively,
where $r_X=\sqrt{|\Delta_X|}$. Both local averages acquire the
same factor $e^{-|\Delta_X|/4}$. Doing this on both sides
preserves separability and gives
\begin{equation*}
    \mathcal S(\theta'_A,\theta'_B)\geqslant
    e^{-(|\Delta_A|+|\Delta_B|)/4}\mathcal S(\theta_A,\theta_B).
\end{equation*}
Exchanging primed and unprimed quantities proves the reverse
bound in Eq.~\eqref{eq:Scontinuity} and hence continuity.

Use the finite clock and shift matrices on each side.
By convexity we may take pure product states. For each local
vector, Eq.~\eqref{eq:Mring} supplies a real unit vector for
which the real parts of both averages dominate the original
moduli. Conversely, $|\re z|\leqslant |z|$. Thus,
with the notation of Eq.~\eqref{eq:Smoments}, we have
\begin{equation}\label{eq:Sfinite}
    \mathcal S(\theta_A,\theta_B)=
    \max_{\|a\|=\|b\|=1}(u_Au_B+v_Av_B),
\end{equation}
where $a\in\mathbb R^{q_A}$ and $b\in\mathbb R^{q_B}$.
At a maximum, fixing $b$ makes $a$ a top eigenvector of
$H_{\theta_A}(u_B,v_B)$, and conversely for $b$. Both Rayleigh
quotients equal the maximum. This gives Eq.~\eqref{eq:Scoupled}
with $s=\mathcal S$, and Eq.~\eqref{eq:Sreal} rules out a larger
solution.

Finally, the objective and the two unit-sphere constraints in
Eq.~\eqref{eq:Sfinite} are polynomial with real algebraic
coefficients, since the clock entries are roots of unity.
By the Tarski--Seidenberg theorem~\cite{BasuPollackRoy2006},
the set of attainable values is semialgebraic over the real
algebraic numbers. Its maximum exists by compactness and must
be algebraic, since the signs of finitely many nonzero polynomials
over this field are locally constant at any transcendental point.

\section{Proof of Theorem~\ref{thrm:PPT}}

The argument for Eq.~\eqref{eq:Mrep} also works for the PPT
supremum. The auxiliary system can be added, measured and
discarded entirely on one side of the partition.

To see this explicitly, partial transposition permutes the entries
in a product basis and hence preserves the Hilbert--Schmidt norm.
If $\rho^{\Gamma_A}\succeq0$, it has trace one because the
diagonal is unchanged. For a local operation with
$K=K_A\otimes K_B$ and $L=\overline{K_A}\otimes K_B$ we have
\begin{equation*}
    (K\rho K^\dagger)^{\Gamma_A}=L\rho^{\Gamma_A}L^\dagger.
\end{equation*}
Consequently conditioning on an outcome, summing over outcomes
and tracing out local systems all preserve positivity of the
partial transpose. Appending a local state does so as well.

Write $U_X=W_{\xi_X}$ and $V_X=W_{\zeta_X}$ for $X=A,B$.
In the proof of Eq.~\eqref{eq:Maux} take $U=U_A\otimes U_B$ and
$V=V_A\otimes V_B$, with the auxiliary system on $A$.
Every conditional state $\rho_j$ is PPT, and the product extension
used for the reverse inequality is PPT. Thus Eq.~\eqref{eq:Maux}
holds with both suprema restricted to PPT states. Applying it
twice to the three local factors in Eq.~\eqref{eq:Mtransfer}
allows us to replace $U_A,V_A$ by any pair with the same
commutation phase. We can do the same on $B$.

This proves Eq.~\eqref{eq:PPT} and $2\pi$-periodicity in each
argument, including the case of commuting local unitaries.
If $\theta_A,\theta_B$ are rational multiples of $2\pi$, we can
choose the clock and shift matrices of Eq.~\eqref{eq:PPTclockShift}
on each side. The set $\mathcal T$
is compact, giving the maximum in Eq.~\eqref{eq:PPTfinite}.
Its algebraicity follows from Eq.~\eqref{eq:PPTcoeffModuli}
by the same projection argument as for Theorem~\ref{thrm:S}.

Transposing both unitaries on $A$ reverses their commutation
phase. Their global averages are unchanged if we simultaneously
replace $\rho$ by $\rho^{\Gamma_A}$, since
\begin{equation*}
    \tr[\rho(U_A\otimes U_B)]
    =\tr[\rho^{\Gamma_A}(U_A^{\mathsf T}\otimes U_B)].
\end{equation*}
The identity follows by truncating in a product basis, since
the truncations of both states converge in trace norm.
Partial transposition on $A$ maps the PPT states onto themselves,
which proves evenness in $\theta_A$. Since
$\rho^{\Gamma_B}=(\rho^{\Gamma_A})^{\mathsf T}$, the PPT condition
is symmetric under interchange of the parties. This gives
exchange symmetry and evenness in $\theta_B$ as well.
Finally, the local vacuum extensions used in the proof
of Theorem~\ref{thrm:S} preserve the PPT property, giving
Eq.~\eqref{eq:PPTcontinuity}.

The packets of Eq.~\eqref{eq:Mpackets} also give a normalizable
approximation to the ideal map \eqref{eq:PPTGKPmap}. On either side
write $\theta=2\pi p/q\ne0$ in lowest terms, omitting the party
label, and put
$a=\sqrt{|\theta|}$, $\ell=2\pi/a$. In the one-mode coordinates
$U=e^{iaQ}$, $V=e^{i\,\mathrm{sgn}(\theta)aP}$, replace each
comb by $N>|p|$ copies of a normalized packet $b_\delta$
supported in $(0,\delta)$, with $\delta<\ell/q$. Define
\begin{equation}\label{eq:PPTisometry}
    (T\ket j)(x)=\frac{1}{\sqrt N}\sum_{m=0}^{N-1}
    b_\delta\bigl(x-\ell(m+pj/q)\bigr).
\end{equation}
Coprimality makes the packet centers distinct multiples of
$\ell/q$, so $T$ is an isometry. Directly
\begin{equation*}
    \begin{aligned}
        T^\dagger U T &=D_\theta\int_0^\delta e^{iax}|b_\delta(x)|^2\,dx,\\
        T^\dagger V T &=S-\frac{|p|}{N}\ket{q-1}\bra0.
    \end{aligned}
\end{equation*}
Indeed, $V$ shifts each center by $-p\ell/q$. Only the step from
$j=0$ to $q-1$ changes $m$ to $m-p$, losing $|p|$ overlaps.
Thus the two compressions converge to $D_\theta,S$ as
$\delta\to0$ and $N\to\infty$. The local isometries thus map
a maximizing matrix to PPT states whose two Weyl averages
converge to the desired values. On a side with zero symplectic product, simultaneous
squeezing as in Theorem~\ref{thrm:G} suffices.

\emph{Proof of Eq.~\eqref{eq:PPTpi}.}
The case $\mathcal P(0,\theta)=\mathcal M(\theta)$ follows
by using the scalar pair $(1,1)$ on $A$. For
$\mathcal P(\pi,\theta)$, take $\theta/(2\pi)$ rational first.
In Eq.~\eqref{eq:PPTfinite}, $D_A=Z$ and $S_A=X$ are symmetric
Pauli matrices. Both averages are therefore unchanged by replacing
$\sigma$ by $\tau=(\sigma+\sigma^{\Gamma_A})/2$.

To see that $\tau$ is separable, we can first add $\epsilon I$
and take $\epsilon\to0^+$ at the end, since the finite-dimensional
separable cone is closed. A local filter on $B$ given by the
inverse square root of the upper left block then puts the matrix
in the form
\begin{equation*}
    \begin{pmatrix}I&K\\ K&L\end{pmatrix},
    \qquad K=K^\dagger,\quad L-K^2\succeq0.
\end{equation*}
Here $K$ is Hermitian by invariance under $\Gamma_A$, and the
last inequality is the Schur complement condition. Writing
$K=\sum_j k_j P_j$ and $\ket{w_j}=\ket0+k_j\ket1$, we obtain
\begin{equation*}
    \begin{pmatrix}I&K\\ K&L\end{pmatrix}
    =\sum_j\ket{w_j}\bra{w_j}\otimes P_j
     +\ket1\bra1\otimes(L-K^2).
\end{equation*}
This is a sum of positive product operators, and undoing the
filter preserves that property. Thus separable states already
give the finite PPT maximum. By Theorem~\ref{thrm:S} and its
finite reduction, $\mathcal P(\pi,\theta)=\mathcal S(\pi,\theta)$.
Continuity and Eq.~\eqref{eq:Squarter} give the result for all
real $\theta$.

\emph{Proof of Eq.~\eqref{eq:PPTgap}.}
Equation~\eqref{eq:Splateau} gives $\mathcal S(\pi/2,\pi/2)=1$.
To exceed this value in Eq.~\eqref{eq:PPTfinite}, take both
local dimensions equal to four and read all indices modulo four.
As in Eq.~\eqref{eq:PPTfifthEigenvectors}, put
\begin{equation*}
    \ket{\psi_{rk}}=\tfrac12\sum_{j=0}^3 i^{kj}\ket{j,r-j}.
\end{equation*}
Define $R=\sum_{r,k}p_{rk}\ket{\psi_{rk}}\bra{\psi_{rk}}$ and
$\sigma=R^{\Gamma_A}$ with
\begin{equation*}
    (p_{rk})=\frac1{72}
    \begin{pmatrix}
        16&5&1&5\\
        9&0&0&0\\
        9&0&0&0\\
        16&5&1&5
    \end{pmatrix}.
\end{equation*}
The entries are nonnegative and sum to one, so
$\sigma^{\Gamma_A}=R\succeq0$ and $\tr\sigma=1$.
To check $\sigma\succeq0$, take the partial transpose of each
projector. The matrix $288\sigma$ splits into four blocks
indexed by the difference $d$ of the two basis labels. In the
basis $\ket{j,j-d}$ the block entries are
\begin{equation*}
    B^{(d)}_{j\ell}=72\sum_{k=0}^3 p_{j+\ell-d,k}\,i^{k(\ell-j)}.
\end{equation*}
We have $B^{(d+2)}_{j+1,\ell+1}=B^{(d)}_{j\ell}$ and
$B^{(1)}_{-j,-\ell}=B^{(0)}_{j\ell}$, the latter by
$p_{-r-1,-k}=p_{rk}$. Thus all blocks are permutations of
the same positive semidefinite matrix
\begin{equation*}
    \begin{aligned}
        B^{(0)}&=2uu^{\mathsf T}+vv^{\mathsf T},\\
        u&=(3,2,3,2)^{\mathsf T},\quad
        v=(3,-1,-3,1)^{\mathsf T}.
    \end{aligned}
\end{equation*}
Hence $\sigma$ is PPT. The kets $\ket{\psi_{rk}}$ have
eigenvalues $i^r$ and $i^{-k}$ under $\mathsf D^{\Gamma_A}$
and $\mathsf S^{\Gamma_A}$, respectively. We obtain
\begin{equation*}
    \begin{aligned}
        \tr(\sigma\mathsf D)&=\sum_{r,k}i^r p_{rk}=(1-i)/4,\\
        \tr(\sigma\mathsf S)&=\sum_{r,k}i^{-k}p_{rk}=2/3.
    \end{aligned}
\end{equation*}
Adding the moduli gives $\mathcal P(\pi/2,\pi/2)
\geqslant\sqrt2/4+2/3>1$, proving the strict inequality.

\emph{Proof of Eq.~\eqref{eq:PPTfifthBounds}.}
Let $\theta=2\pi/5$ and $\lambda=(8+2\sqrt5)/11$.
For the first equality we use the reduction to probability
tables in Eq.~\eqref{eq:PPTfifthReduced}. The main text shows
that $Q_{\alpha,\beta}\succeq0$ and $H(x_r,y_k)\geqslant0$
for all phases. Thus both terms on the right of
Eq.~\eqref{eq:PPTfifthDeficit} are nonnegative for every
feasible table. Maximizing over the phases as in
Eq.~\eqref{eq:PPTfifthPhases} gives $|z_D|+|z_S|\leqslant\lambda$.
The PPT state in Eq.~\eqref{eq:PPTcoeffState} has
$z_D=z_S=\lambda/2$, proving $\mathcal P(\theta,\theta)=\lambda$
as in Eq.~\eqref{eq:PPTfifth}.

For the separability bound, Eqs.~\eqref{eq:Sequal} and
\eqref{eq:M2} reduce the problem to maximizing the largest
eigenvalue of $H_\theta(a,b)$ for $a=\cos\phi$, $b=\sin\phi$
and $0\leqslant\phi\leqslant\pi/2$, then squaring it.
Since $b\geqslant0$, taking the absolute values of the entries
of a top eigenvector cannot decrease its Rayleigh quotient.
The normalized nonnegative top eigenvector is unique by
Theorem~\ref{thrm:M2}. It is therefore invariant under the
reflection $j\mapsto-j$, which commutes with $H_\theta(a,b)$.
In the basis $\ket0$,
$(\ket1+\ket4)/\sqrt2$, $(\ket2+\ket3)/\sqrt2$ the even
restriction is
\begin{equation*}
    T(a,b)=\begin{pmatrix}
        a&b/\sqrt2&0\\
        b/\sqrt2&a\cos\theta&b/2\\
        0&b/2&a\cos(2\theta)+b/2
    \end{pmatrix}.
\end{equation*}
At $a=b=1/\sqrt2$ this matrix is $T(1,1)/\sqrt2$.
The characteristic polynomial of $T(1,1)$ factors as
\begin{equation*}
    \left(z-\frac{3-\sqrt5}{4}\right)
    \left(z^2-\frac{1+\sqrt5}{4}z-1\right).
\end{equation*}
Thus the largest eigenvalue at $a=b=1/\sqrt2$ is
\begin{equation*}
    L=\frac{1+\sqrt5+\sqrt{70+2\sqrt5}}{8\sqrt2}.
\end{equation*}

To prove optimality, put $x=a+b\in[1,\sqrt2]$. Expanding
$\det(LI-T(a,b))$ and using $ab=(x^2-1)/2$ gives
\begin{equation*}
    \begin{aligned}
        f(x)={}&L^3-\tfrac{x}{2}L^2-\tfrac34L+\tfrac{x^3}{4}\\
        &+\tfrac{x^2-1}{16}
        \bigl[(3+\sqrt5)L-(5+\sqrt5)x\bigr].
    \end{aligned}
\end{equation*}
Since $1<L<\sqrt2$, throughout this interval
\begin{equation*}
    f''(x)=\frac{(3+\sqrt5)L-3(1+\sqrt5)x}{8}<0.
\end{equation*}
At $x=1$ the largest eigenvalue is $1$, so $f(1)>0$,
whereas $f(\sqrt2)=0$. Concavity gives $f(x)>0$ for
$1\leqslant x<\sqrt2$. The largest eigenvalue is continuous
in $\phi$ and equals $1$ at both endpoints. It can therefore
reach $L$ only at $\phi=\pi/4$. Consequently
\begin{equation*}
    \mathcal S(\theta,\theta)=L^2
    =\frac{19+\sqrt5+\sqrt{110+38\sqrt5}}{32},
\end{equation*}
which proves the second equality.

\section{Proof of Theorem~\ref{thrm:W}}

Mix the corresponding modes of two $n$-mode systems on balanced
beam splitters and retain the output with quadratures
$(r_A+r_B)/\sqrt2$. Write $U$ for the beam-splitter unitary and
$\Phi(\sigma)=\tr_B(U\sigma U^\dagger)$. By Eq.~\eqref{eq:BSWeyl}
each local symplectic product is $\theta/2$, so
\begin{equation}\label{eq:WPPT}
    \sup_{\sigma\in\mathrm{PPT}(A|B)} C_{\Phi(\sigma)}(\xi,\zeta)
    =\mathcal P(\theta/2,\theta/2).
\end{equation}

The key observation is that partial transposition turns the
retained quadratures into commuting observables
\begin{equation*}
    R_{2j-1}=\frac{x_{A,j}+x_{B,j}}{\sqrt2},\qquad
    R_{2j}=\frac{p_{B,j}-p_{A,j}}{\sqrt2}.
\end{equation*}
Let $E_R$ be their joint spectral measure. For any trace-class
$\sigma$ with trace-class partial transpose, transposing the
first factor in Eq.~\eqref{eq:BSWeyl} gives
\begin{equation*}
    \tr[\Phi(\sigma)W_u]=\tr[\sigma^{\Gamma_A}e^{iu\cdot R}].
\end{equation*}
Taking inverse Fourier transforms, in the sense of distributions
if necessary, yields
\begin{equation}\label{eq:Wcommuting}
    w_{\Phi(\sigma)}(z)\,d^{2n}z
    =\tr[\sigma^{\Gamma_A} E_R(dz)].
\end{equation}
For a PPT input the right-hand side is a probability measure.
The output Wigner function is continuous, as it is proportional
to the expectation of displaced parity. Hence it is nonnegative
everywhere~\cite{Zaw2024}, giving
$\mathcal P(\theta/2,\theta/2)\leqslant\mathcal W(\theta)$.

For the converse, take $\rho\in\mathrm W_+$ and run the beam
splitters backwards with a thermal auxiliary state. With $\hat N$
the total photon number on $n$ modes, set
$T=e^{-\epsilon\hat N}$ and $F=T\otimes T$ for $\epsilon>0$.
Conservation of total photon number gives $UF=FU$, so the
positive trace-class input before normalization is
\begin{equation}\label{eq:Wfilter}
    Q_\epsilon=U^\dagger[(T\rho T)\otimes T^2]U
              =F U^\dagger(\rho\otimes I)U F.
\end{equation}

Equation~\eqref{eq:Wcommuting} also proves that this input is PPT.
Take a finite superposition $\ket f$ of product Fock states and
put $\ket g=F\ket f$. Since $T^{\mathsf T}=T$ in the position
basis, we have
\begin{equation*}
    \begin{aligned}
        \bra f Q_\epsilon^{\Gamma_A}\ket f
        &=\tr\bigl[\rho\,\Phi((\ket g\bra g)^{\Gamma_A})\bigr]\\
        &=(2\pi)^n\int w_\rho(z)\,\bra g E_R(dz)\ket g
        \geqslant0.
    \end{aligned}
\end{equation*}
The second line uses the Wigner overlap formula and
Eq.~\eqref{eq:Wcommuting} with $\sigma=(\ket g\bra g)^{\Gamma_A}$.
The finite Fock support makes both $\sigma$ and its partial
transpose finite rank. Since $Q_\epsilon^{\Gamma_A}$ is
Hilbert--Schmidt, positivity extends by density to all vectors.

Finally, the normalized PPT inputs have reduced outputs
\begin{equation}\label{eq:Wlimit}
    \Phi\left(\frac{Q_\epsilon}{\tr Q_\epsilon}\right)
    =\frac{T\rho T}{\tr(T\rho T)}
    \xrightarrow[\epsilon\to0^+]{}\rho
\end{equation}
in trace norm, since the contractions $T$ converge strongly to
$I$. Continuity of the two Weyl averages and Eq.~\eqref{eq:WPPT}
now give the reverse inequality.

\bibliography{references}

\end{document}